\documentclass{optica-article}

\journal{opticajournal} % for journals or Optica Open

\articletype{Research Article}

\usepackage{bm}  
\usepackage{graphicx}   % 插图
\usepackage{subcaption} % 提供 subfigure 环境（推荐）
\usepackage{booktabs}
\usepackage{float} 
\usepackage{siunitx}
\usepackage{multirow}
\usepackage{booktabs}
\usepackage{subcaption}

\usepackage{threeparttable}

\newcommand{\colhead}[2]{\multicolumn{1}{c}{#1\,#2}}

\newcommand{\refval}{---}

\begin{document}

\title{Emergent Fourier Signatures in Hierarchical Non-Depolarizing Systems: Analysis of Angle-Resolved Mueller Matrices}

\author{Yuxuan Mao,\authormark{1} Irene Estévez\authormark{1} ,Adrián Moya\authormark{2,3}, Eva María Calzado\authormark{2,3}, Ernesto Asensio\authormark{4}, Andrés Márquez\authormark{2,3} , Juan Campos,\authormark{1} Angel Lizana\authormark{1*}}

\address{\authormark{1}Optics Group, Department of Physics, Universitat Autònoma de Barcelona, Bellaterra 08193, Spain\\
\authormark{2}I.U. Física Aplicada a las Ciencias y las Tecnologías, Universidad de Alicante, 03690, San Vicente del Raspeig, Spain\\
\authormark{3}Dept. Física, Ingeniería de Sistemas y Teoría de la Señal, Universidad de Alicante, 03690, San Vicente del Raspeig, Spain\\
\authormark{4}Technical Services, Department of Physics, Universitat Autònoma de Barcelona, Bellaterra 08193, Spain}

\email{\authormark{*}Angel.lizana@uab.cat} 

%% email address is required; see note below about the corresponding author designation

% use {asbstract*} to suppress the copyright line. Copyright information will be added in production

\begin{abstract*} 

Accurate identification and physical characterization of hierarchical polarization structures are essential for recovering the underlying architecture of advanced multilayer polarization systems from polarimetric measurements. Conventional decompositions describe the net polarimetric response but cannot, in general, uniquely identify the constituent layers from a single Mueller matrix measurement. Here we introduce a deep-learning based structure-adaptive inversion framework that exploits the emergent Fourier signatures of angle-resolved Mueller matrices. The angular response is compactly encoded by Fourier-series coefficients that preserve configuration-related polarimetric information.  Fourier-series based Vision Transformer first infers the most plausible sequence of linear diattenuating and linear retarding elements. This predicted structure then fixes the dimensionality and physical parameterization of a Mueller-cascade model, whose layer-resolved parameters are estimated by minimizing a Fourier-domain data-consistency loss in addition to physics-based priors. 

On simulated nondepolarizing datasets, the trained deep-learning framework reached 95.18\% ($\leq 3$ elements) and 87.60\% ($\leq 5$ elements) configuration accuracy. Multilayer-system experiments provided quantitative validation, giving 86.15\% classification accuracy with absolute parameter deviations $<5\%$. Qualitative experimental validation on dual-wavelength dye-doped liquid-crystal (DDLC) cells showed that the inferred structure and extracted parameters, including their voltage dependence, matched physical expectations.These results establish a powerful data-driven route from angle-resolved polarimetry to adaptive physical-model selection and layer-resolved parameter recovery, providing an interpretable inversion strategy for complex multilayer polarization systems. To the best of our knowledge, this is the first framework to jointly perform deep-learning-based structure classification and parameter inversion for multilayer polarization cascades, enabling automated polarimetric characterization of complex optical systems.

% This template contains important information on submissions to Optica Publishing Group journals. We encourage authors to focus foremost on their content and not on formatting. The template is provided as a guide, but following the visual styling is optional. Each manuscript will be formatted in a consistent way during production. Authors also have the option to \href{https://opticaopen.org}{submit articles} to the Optica Publishing Group preprint server, \href{https://opticaopen.org/figshare}{Optica Open}. You may find it helpful to use our optional \href{https://preflight.paperpal.com/partner/optica/opticapublishinggroupjournals}{Paperpal manuscript readiness check}  and \href{https://languageediting.optica.org/}{language polishing service}. Note that copyright and licensing information should not be added to your journal or Optica Open manuscript. 

\end{abstract*}

%%%%%%%%%%%%%%%%%%%%%%%%%%  body  %%%%%%%%%%%%%%%%%%%%%%%%%%
\section{Introduction}

% These polarization changes are sensitive to the optical anisotropy and microstructure of the sample, thereby providing information beyond conventional intensity measurements.

Characterized by the orientation and ellipticity of the optical electric-field oscillation, polarization is highly sensitive to light–matter interactions. In these interactions, reflection, scattering, absorption, and other complex processes alter the deterministic polarization states or statistical distributions of polarization, yielding distinct polarimetric signatures that reflect the sample’s intrinsic optical properties~\cite{goldstein2003,gil2022}. Polarimetry therefore enables the characterization of anisotropy and microstructural properties by quantifying how polarization state is altered by the sample~\cite{solomon1981,farlow2002,trippe2014,chipman2018}, which make it an important tool in a wide range of disciplines, including atmospheric science~\cite{dubovik2019}, remote sensing~\cite{yan2020}, machine vision\cite{Zhou:24}, biomedical imaging~\cite{ramellaroman2020,he2021}, and advanced materials and nanostructure analysis~\cite{petrik2014, marquez2019,li2024,Kbashi:26,Ahmad:26}.

% petrik2014, 
% The measured Mueller matrix represents the combined response of the sample within the spatial and optical sampling volume of the measurement system. For single-point detection of a relatively homogeneous sample, the measured response is primarily determined by the cumulative interaction of the incident light with structures distributed along the optical path, making the layer-wise organization of the sample a key factor in its interpretation. In imaging systems, however, the finite spatial resolution of the detector introduces an additional spatial dimension: each detector pixel integrates the optical response over a finite spatial extent, such that multiple microstructural components within the sampling area can contribute to the measured Mueller matrix. Consequently, the measured response can be influenced not only by the hierarchical organization along the optical path but also by the lateral spatial distribution of microstructures and their interaction with the spatial sampling characteristics of the imaging system. 

Within the Stokes–Mueller formalism~\cite{goldstein2003,gil2022}, the Mueller matrix provides a powerful and general linear-representation framework for comprehensively characterizing the polarization-altering properties of samples such as diattenuation, birefringence, and depolarization~\cite{chipman1996,he2018,arteaga2023}. The nature of multiple intertwined physical contributions depends strongly on the structural organization of the sample, which is influenced not only by the lateral spatial distribution of the microstructures but also by the layer-wise organization along the optical path. These considerations form a fundamental motivation for the development of different Mueller matrix decomposition approaches, which provide meaningful physically interpretable descriptors by imposing physically motivated constraints. Representative approaches, including the Lu--Chipman decomposition~\cite{lu1996}, symmetric decomposition~\cite{ossikovski2009}, and arrow decomposition~\cite{gil2013}, model the measured Mueller matrix using prescribed combinations or architectures of elementary polarization effects. For example, the Lu--Chipman decomposition represents the Mueller matrix as a serial product of a diattenuator, a retarder, and a depolarizer, corresponding respectively to polarization-dependent attenuation, phase retardance, and depolarization. The symmetric decomposition adopts a different architecture in which two retarders sandwich a central depolarizer, while the arrow decomposition provides an equivalent arrow-form representation that characterizes the polarizing and depolarizing properties of the overall Mueller matrix. These product-based decompositions have been extensively validated and remain essential for extracting physically interpretable polarimetric descriptors. Nevertheless, the extent to which these decompositions can be assigned a direct physical meaning depends on how closely their prescribed architecture reflects the actual structure of the sample. This limitation becomes particularly acute in cascaded photonic architectures, such as twisted bilayer (moiré) metasurfaces~\cite{wu2017moire}, multi-twist liquid-crystal polymer stacks~\cite{tabiryan2021advances}, dye-doped liquid-crystal (DDLC) devices~\cite{yaroshchuk2011photoalignment,fuh2019optical,moya2026all}, and bio-inspired helicoidal (Bouligand) photonic structures~\cite{mitov2012cholesteric}, where multiple polarization effects interact sequentially and Mueller matrix multiplication is generally noncommutative. In such cases, the decomposition may identify an equivalent sequence of polarization effects that reproduces the measured Mueller matrix, even though this sequence does not faithfully represent the physical construction of the sample. It is desirable to have a structure-adaptive parameterization based on the actual constituents, as it would improve structural metrology, facilitate the identification of structure–property relationships, and support the inverse design, precision fabrication, and process control of advanced materials.

This consideration naturally suggests extending the measurement beyond a single sample orientation. Compared with a single Mueller matrix, this orientation-dependent response provides additional constraints on the physical origins of the measured polarization effects. Polarimetric measurements incorporating an angular dimension have been explored in several experimental geometries. Conoscopic and back-focal-plane approaches, for example, resolve the Mueller response over a range of propagation directions\cite{arteaga2017Cono,samlan2018,estevez2019}. Simulation studies have likewise shown that Mueller matrix elements can vary systematically with illumination and observation geometry~\cite{ramella05,du2014}. These studies demonstrate the broader value of angularly diversified polarimetric measurements. Motivated by these considerations, we introduce sample orientation as a distinct and readily accessible measurement dimension. The illumination and detection geometries remain fixed, while the sample is rotated azimuthally about the optical axis. For a hierarchical structure, the angular harmonics measured Mueller matrix elements depend jointly on the number of structural layers, their optical properties, and relative orientations. The complete orientation-resolved measurement must instead be treated as a high-dimensional structured signal, which nartually lead us to use deep learning to integrate the correlated angular and polarimetric features, learn their latent representations, and establish a data-driven mapping between the measured response and the underlying hierarchical organization.

Deep learning has increasingly been applied in polarization optics to establish mappings that are difficult to formulate analytically. Previous studies have used generative adversarial networks to retrieve Mueller matrices from snapshot Stokes measurements~\cite{si2022}, recurrent neural networks to reconstruct complete Mueller matrices from partial measurements~\cite{chae2024}, and diffusion models to generate virtual staining from polarimetric images~\cite{zheng2025diffusion}. These developments demonstrate the ability of deep learning to connect incomplete or high-dimensional polarimetric observations with more informative physical or application-oriented representations. Specifically, orientation-resolved Mueller measurements require a model that can integrate local modulations and long-range correlations across the complete rotation sequence. Convolutional Neural Networks (CNNs) are effective at extracting local patterns~\cite{he2016deep,alzubaidi2021review}, whereas Recurrent Neural Networks (RNNs) model ordered dependencies through sequential propagation~\cite{sherstinsky2020}. However, neither provides a direct mechanism for jointly relating all angular positions, therefore Vision Transformer (ViT)~\cite{dosovitskiy2021} is adopted, representing each orientation-dependent Mueller observation as a token and using self-attention to model correlations between both neighboring and widely separated orientations. By integrating the multiple Mueller elements within each token and establishing global relationships across the angular dimension, the ViT provides a unified representation of the complete polarimetric sequence. This enables hierarchy-dependent signatures distributed throughout the angular response to be learned without requiring an explicit correspondence between individual Mueller matrix features and specific structural parameters.

Altogether, this work shifts the paradigm of Mueller matrix interpretation: instead of decomposing the Mueller matrix under a presumed physical model, it learns to read the sample's layered architecture directly from the frequency content of its angle-resolved response. In doing so, it bridges physical interpretability and data-driven analysis, extending the reach of Mueller matrix characterization to multi-layer systems that remain inaccessible to conventional decomposition methods.

% Compared to frequency-domain ViT variants such as GFNet (which employs global Fourier filtering for efficiency but lacks explicit multi-scale handling), Wave-ViT (integrating wavelet transforms for lossless decomposition yet requiring higher computational overhead for wavelet operations), and SpectFormer (hybridizing spectral layers with attention for balanced performance but introducing complexity in interleaved modules),

% The proposed formulation offers a unified, rotation-aware framework for accurate recovery of system architecture and intrinsic optical parameters with minimal measurement complexity, making it particularly suited to non-depolarizing media like polymer films, nanostructured layers, and well-resolved anisotropic materials, thereby broadening the practical utility of Mueller polarimetry.

 % We encourage authors preparing submissions to focus foremost on their content and not on formatting. This template is provided as a guide, but following the visual styling is optional. Each manuscript will be formatted in a consistent way during production. Authors also have the option to  \href{https://opticaopen.org}{submit articles} to the Optica Publishing Group preprint server, \href{https://preprints.opticaopen.org}{Optica Open}. You may find it helpful to use our optional \href{https://preflight.paperpal.com/partner/optica/opticapublishinggroupjournals}{Paperpal} manuscript readiness check and \href{https://languageediting.optica.org/}{language polishing service}.  

\section{Methodology}
\label{Methodology}
\subsection{Modelling of multi-layer non-depolarizing systems}

Within the Stokes--Mueller formalism, the Mueller matrix provides a complete linear representation of how a medium transforms the polarization state of light, encompassing dichroism, birefringence and depolarization within a unified framework. As the simplest and most fundamental instance of this formalism, non-depolarizing systems, which composed solely of diattenuators and retarders, present an exact, analytically tractable description, while remaining naturally embedded within the broader Mueller matrix framework. For a hierarchically structured sample composed of multiple optically distinct layers, the overall Mueller matrix can be expressed as a serial matrix product of the Mueller matrices associated with each constituent layer, where each layer is treated as an independent effective polarization element and explicit interlayer coupling effects are neglected. In the most general non-depolarizing case, each layer can be modeled as either a linear diattenuator or a linear retarder, whose Mueller matrices, expressed at an arbitrary orientation angle $\theta$, are given in Eqs~(\ref{rotated-polarizer}) and~(\ref{rotated-retarder})\cite{goldstein2003,gil2022}, respectively.

% , providing a principled basis upon which more general, depolarizing systems can later be incorporated

\begin{equation}
M_p(\gamma,\theta) =
\begin{pmatrix}
1 & \cos 2\gamma \cos 2\theta & \cos 2\gamma \sin 2\theta & 0 \\
\cos 2\gamma \cos 2\theta & \cos^2 2\theta + \sin 2\gamma \sin^2 2\theta & (1 - \sin 2\gamma) \sin 2\theta \cos 2\theta & 0 \\
\cos 2\gamma \sin 2\theta & (1 - \sin 2\gamma) \sin 2\theta \cos 2\theta & \sin^2 2\theta + \sin 2\gamma \cos^2 2\theta & 0 \\
0 & 0 & 0 & \sin 2\gamma
\end{pmatrix}
\label{rotated-polarizer}
\end{equation}

\begin{equation}
M_r(\phi,\theta) =
\begin{pmatrix}
1 & 0 & 0 & 0 \\
0 & \cos^2 2\theta + \cos \phi \sin^2 2\theta & (1 - \cos \phi) \sin 2\theta \cos 2\theta & -\sin \phi \sin 2\theta \\
0 & (1 - \cos \phi) \sin 2\theta \cos 2\theta & \sin^2 2\theta + \cos \phi \cos^2 2\theta & \sin \phi \cos 2\theta \\
0 & \sin \phi \sin 2\theta & -\sin \phi \cos 2\theta & \cos \phi
\end{pmatrix}
\label{rotated-retarder}
\end{equation}

where $\theta$ denotes the orientation of the optical axis with respect to a fixed laboratory reference frame, $\gamma$ characterizes the diattenuation ($D=\cos 2\gamma$), and $\phi$ denotes the phase retardance. Therefore, the overall Mueller matrix of an $n$-layer non-depolarizing system is then given by the normalized serial product in Eq~(\ref{eq.normalized_serial_product}):

\begin{equation}
\hat{\mathbf{M}}(\vec{P}, \vec{\theta}, \vec{\Delta}) =
\frac{1}{M_{00}} \prod_{i=1}^{n} M_i(P_i, \theta_i),
\quad \text{where } M_i \in \{ M_p(\gamma_i, \cdot),\ M_r(\phi_i, \cdot) \}, \quad \theta_i = \theta + \Delta_i
\label{eq.normalized_serial_product}
\end{equation}

Here, $\vec{P} = (\gamma_1, \phi_1, \ldots)$ collects the intrinsic optical parameters---diattenuation or retardance---of each layer, $\theta$ denotes a global reference orientation, and $\vec{\Delta} = (\Delta_1, \ldots, \Delta_n)$ specifies the relative orientation of each layer's optical axis with respect to this reference, such that $\theta_i = \theta + \Delta_i$ is the absolute orientation of layer $i$. The resulting matrix is normalized by the first element, $M_{00}$, yielding $\hat{\mathbf{M}}$ under standard experimental normalization conventions.

\subsection{Fourier series representation of angle-resolved Mueller matrices}
\label{FS extraction}
Compared to a single measured Mueller matrix, angle-resolved sequential Mueller matrices acquired over a range of rotation angles enable the characterization of angle-dependent behaviors at the element level. Owing to the intrinsic angular dependence of polarization transformations induced by elementary optical components, the Mueller matrix of a multilayer non-depolarizing system, constructed via matrix multiplication of rotated elements, exhibits a structured frequency response: each matrix element varies with the global rotation angle and can thus be naturally expressed as a finite Fourier series. Any sufficiently sampled real-valued function of the rotation angle \(\theta\) that exhibits periodic behavior can be expressed in the following form:
\begin{equation}
f(\theta) \approx B + \sum_{n=1}^{k} \left( w_n^{(c)} \cos(n\theta) + w_n^{(s)} \sin(n\theta) \right)
\label{eq:scalar_fourier}
\end{equation}
where \( B \in \mathbb{R} \) is the DC component, and \( w_n^{(c)} \), \( w_n^{(s)} \in \mathbb{R} \) are the cosine and sine coefficients at frequency \( n \). Since the Fourier basis functions \( \{\cos(n\theta), \sin(n\theta)\} \) are analytically known and orthogonal, the entire angular behavior of the function can be fully determined by its projection coefficients. Therefore, we define a operator \( \mathcal{F}_k \) that extracts these coefficients from a given angular sequence \( \{f(\theta_t)\}_{t=1}^{T} \), sampled at T discrete rotation angles and represented through the approximate Fourier decomposition of Eq~(\ref{eq:scalar_fourier}), yielding a spectral feature vector:
\begin{equation}
\mathcal{F}_k(f) = \left[ B,\; w_1^{(c)},\; w_1^{(s)},\; \dots,\; w_k^{(c)},\; w_k^{(s)} \right]^\top \in \mathbb{R}^{2k+1}
\label{eq:fourier_vector}
\end{equation}

Each Mueller matrix element \( M_{i,j}(\theta) \), when resolved across discrete rotation angles, can be similarly mapped after applying Eq~(\ref{eq:fourier_vector}):
\begin{equation}
\mathcal{F}_k(\vec{M}_{i,j}) = \left[ B[i,j],\; w_1^{(c)}[i,j],\; w_1^{(s)}[i,j],\; \dots,\; w_k^{(c)}[i,j],\; w_k^{(s)}[i,j] \right] \in \mathbb{R}^{2k+1}
\label{eq:element_feature_vector}
\end{equation}

Applying this transformation to all valid entries in a Mueller matrix sequence tensor \( \mathcal{M} \in \mathbb{R}^{T \times 4 \times 4} \), we obtain the global Fourier feature matrix:
\begin{equation}
\bm{F} = \mathcal{F}_k(\mathcal{M}) \in \mathbb{R}^{(2k+1) \times 15}
\label{eq:feature_tensor}
\end{equation}
Here, the second dimension of \( \bm{F} \) corresponds to the 15 independent channels of the Mueller matrix (excluding the intensity \( M_{00} \) after normalization), flattened row-wise. For explicit analytical Fourier-series representations of representative cascade configurations derived under this formulation, please refer to Section~S1.A of Supplement~1.

\subsection{Deep learning enabled non-depolarizing system classification}

The Fourier-series representation provides a compact and efficient description of the angular dependence of the Mueller matrix, while retaining characteristic structural information in the spectral domain. Under constrained physical conditions, several systematic patterns can be directly observed in the resulting Fourier coefficients. For example, when the constituent blocks are restricted to approximate ideal polarizers and half- or quarter-wave retarders, and the maximum number of cascaded layers is controlled, the Fourier-series representations of partial Mueller matrix elements, exhibit pronounced symmetry or antisymmetry relationships between corresponding or spatially related positions. The preliminary analytical derivations and explicit symbolic formulations are detailed in Section S2 of the Supplement 1. These emergent spectral patterns provide physically interpretable signatures of the underlying system configuration and, under such restricted conditions, can be combined explicitly to facilitate system classification. However, as the ranges of the physical parameters are expanded and a broader set of layer combinations is considered, the number and diversity of possible Fourier patterns increase rapidly, making it increasingly difficult to characterize the complete feature space using a small set of explicit rules. To address this complexity, we therefore constructed an extensive simulation dataset spanning a broad range of system configurations and physical parameters, and employed deep-learning-based classification to learn the higher-order relationships embedded in the Fourier-series representations.

\subsubsection{Controlled dataset synthesis}
\label{Sythetic_dataset}

% Thus we prioritize such a strategy, that is training VIT model with synthetic dataset. As described in Section~\ref{Methodology}, we construct a comprehensive simulation that emulates the sequential acquisition of Mueller matrices of multilayer non-depolarizing systems, which is implemented in Python. 
Each Mueller matrix in the synthetic dataset is generated by assembling an $n$-layer system composed of linear diattenuators and linear retarders, using their canonical Mueller matrix representations. All $2^n$ possible sequences of the two basis types are exhaustively enumerated, and for each configuration, the corresponding Mueller matrices are multiplied in order to construct the overall system response. 

For each layer, physical parameters are sampled uniformly: the diattenuation angle $\gamma \in [0, \pi/4]$ for polarizers, and the phase retardance $\phi \in [0, \pi]$ for retarders. We sample $M$ discrete values per parameter. As indicated by Eqs.~(\ref{rotated-polarizer}) and~(\ref{rotated-retarder}), sampling physical parameters near their upper bounds causes a layer to lose its polarization-modulating effect, rendering it effectively identical matrix (unloaded element). This can mislead the model into incorrect predictions—classifying a physically two-layer system as a three-layer one due to the presence of a nominal but functionally insignificant third  layer that contributes little or no measurable polarimetric signature. To simulate the diversity of angle-dependent responses induced by different multilayer configurations, relative orientations between adjacent layers are systematically varied. Specifically, \(N\) representative angles are sampled from the range \( [0^\circ, 180^\circ] \), excluding degenerate zones around \( 0^\circ \) and \( 90^\circ \) (i.e., within \(\pm 5^\circ\)). These variations introduce distinguishable modulation effects in the resulting Mueller matrices, which are essential for capturing structure-specific spectral signatures across different layer combinations. Consider all $2^n$ combinations, $M$ physical parameter sampling and $N$ inter-layer angle sampling, the total dataset size scales as $2^n \cdot M^n \cdot N^{n-1}$.

\begin{figure}[H] % [t] 表示图像浮动位置（t 表示顶部）
\centering % 图像居中
\includegraphics[width=0.8\textwidth]{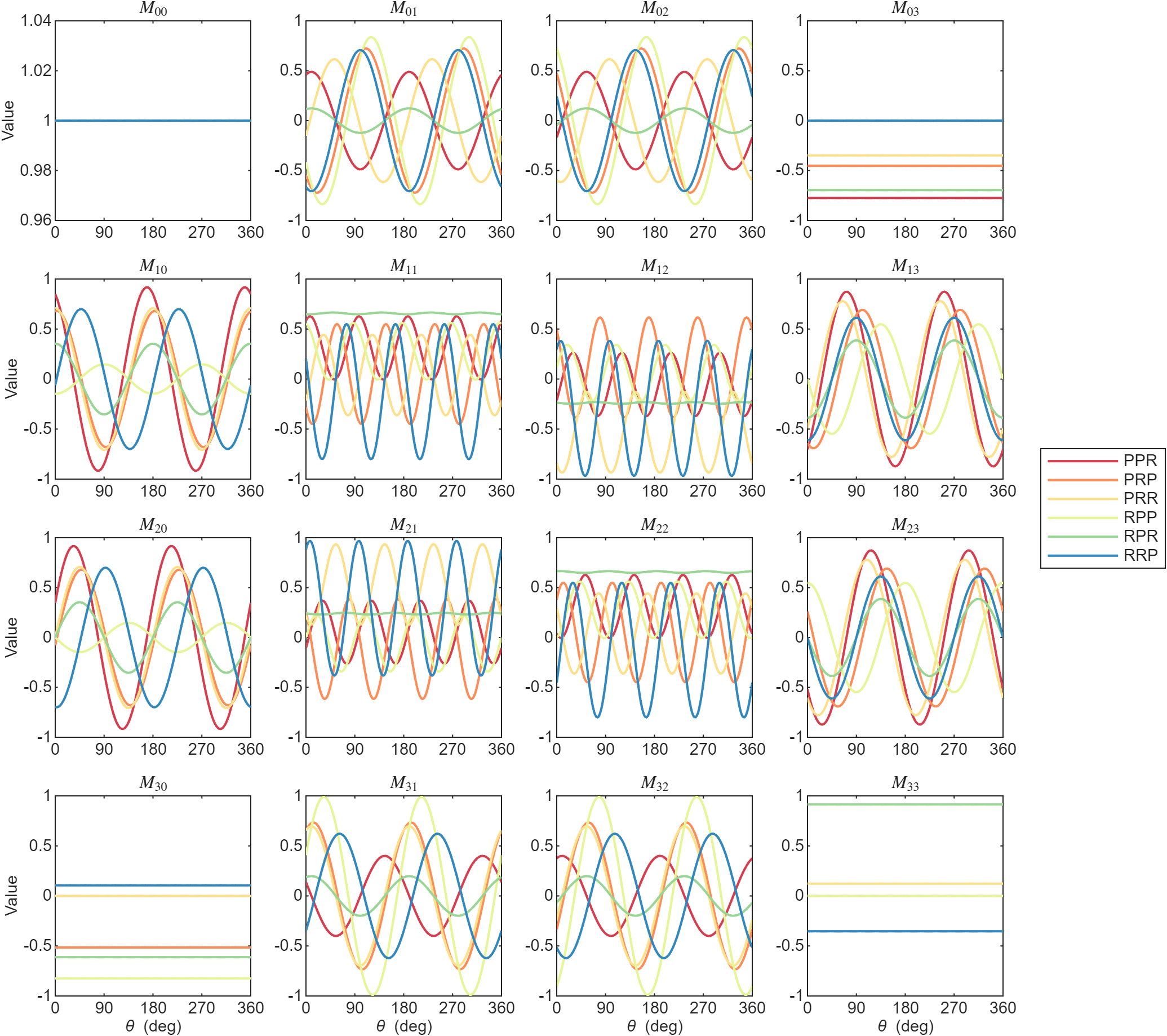} % 使用新文件名，避免空格

\caption{Alterations in frequency-domain characteristics from structural variations: cases within 3-layer construction. Each curve shows a normalized Mueller matrix element $M_{ij}$ of a cascaded system composed of linear diattenuators (P) and linear retarders (R), plotted against the rotation angle $\theta$ of the whole stack; different layer sequences (PPP and RRR excluded) yield distinct angular responses. Parameters: $\gamma=\pi/8$, $\phi=\pi/2$, relative angles of $30^\circ$ (layer 1$\to$2) and $50^\circ$ (layer 2$\to$3).} % 图像标题
\label{subfig_threelayersconstruction} % 图像标签，用于引用
\end{figure}

Figure~\ref{subfig_threelayersconstruction} shows the angle-resolved Mueller matrices of the six mixed P/R three-layer constructions (PPP and RRR excluded) as a function of the global rotation. The structural dependence is encoded by the offset, amplitude and initial phase of each element when fixing the element properties and relative angles. The amplitudes are strongly sequence- and element-dependent: RPR shows the weakest modulation overall (with $M_{11}, M_{12}, M_{21}, M_{22}$ almost flat), PPR gives the largest amplitudes in $M_{10}, M_{20}, M_{13}, M_{23}$, while RPP dominates in $M_{01}, M_{02}, M_{31}, M_{32}$. The sequences also differ in phase: for example, the first peak of $M_{01}$ occurs near $10^\circ$ for PPR and near $120^\circ$ for RPP. Elements at symmetric positions ($M_{01}/M_{02}$, $M_{10}/M_{20}$, $M_{13}/M_{23}$, $M_{31}/M_{32}$) share the same amplitude and differ by phase shift, and $M_{11}+M_{22}$ and $M_{12}-M_{21}$ behave rotation-invariant. This harmonic structure motivates describing each element by its low-order Fourier coefficients.

\subsubsection{Deep learning architecture: Frequency-based ViT}
\label{sec:FVIT}
% \paragraph{Data Representation and Augmentation}

% \paragraph{Network details}
% The Vision Transformer (ViT) departs from conventional convolutional architectures by employing pure self-attention to model global dependencies among input tokens. We repurpose this architecture for classifying the Fourier-coefficient pseudo-images described above, partitioning them into patches that correspond to individual harmonic orders---a domain-specific tokenization that, to our knowledge, has not previously been explored for polarimetric data.

% During preliminary architecture screening, we evaluated several commonly used neural-network paradigms, including convolutional neural networks (CNNs)\cite{he2016deep,alzubaidi2021review}, Vision-Mamba models\cite{zhu2024vision}, and Vision Transformers (ViTs). 

Fundamentally distinct from conventional spatial images, the Fourier-series representation structures the data along two physical axes: harmonic trigonometric coefficients (comprising the constant DC term and the cosine/sine coefficients across harmonic orders) and Mueller-matrix channels. Here, discriminative spectral signatures are intrinsically non-local, emerging from complex cross-channel and cross-harmonic interactions. This structure motivates an architecture capable of modeling global dependencies rather than relying primarily on local spatial correlations. Among the considerable architecture candidates, ViT consistently provided the most favorable classification performance, motivating its use in the subsequent analysis. This empirical observation is also consistent with the structure of the Fourier representation, in which characteristic signatures may emerge from distributed relationships across the coefficient space rather than from localized neighboring features.

\begin{figure}[H]
\centering
\includegraphics[width=1\textwidth]{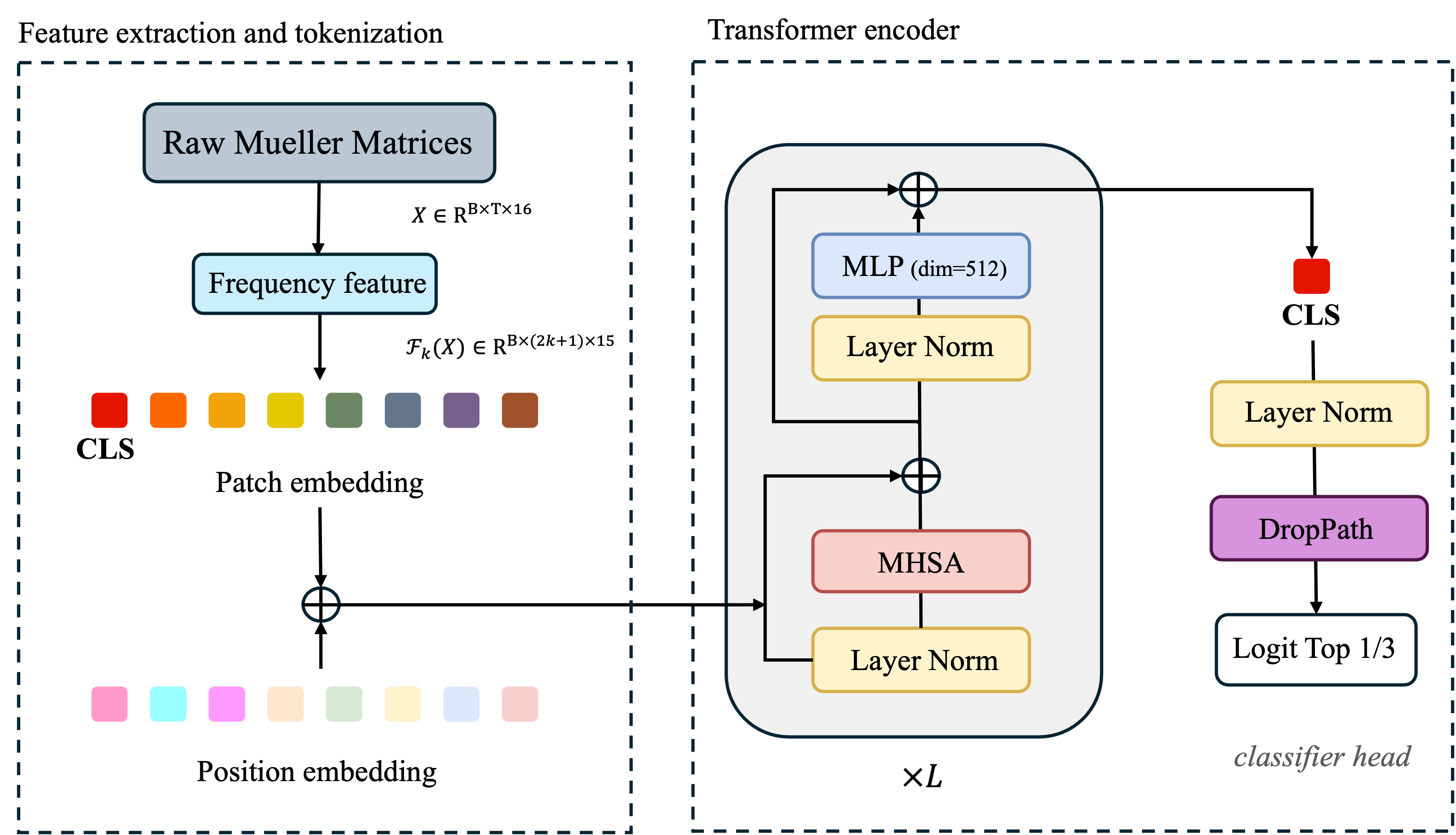}
\caption{Architecture of the Fourier-series Vision Transformer (F-ViT) for multilayer polarization system classification. (Left) Orientation-resolved Mueller matrices $X \in \mathbb{R}^{B \times T \times 16}$ are normalized and transformed into $k$-order Fourier representations $\mathcal{F}_k(X) \in \mathbb{R}^{B \times (2k+1) \times 15}$, then embedded with positional encodings and a learnable CLS token. (Right) Features pass through $L$ Transformer encoder blocks—each containing multi-head self-attention (MHSA) and a 512-dimensional MLP—before a classifier head predicts Top-1/Top-3 logits from the CLS token. Here, $B$, $T$, and $k$ denote batch size, angular length, and Fourier truncation order.}
\label{fig.vit}
\end{figure}

Here, we adapt this architecture to the Fourier-domain representation of angle-resolved Mueller matrix data by defining a domain-specific tokenization scheme in which each token corresponds to a single harmonic order.

Specifically, each sample is represented as a multi-channel Fourier feature map, with the 16 channels corresponding to the elements of the \(4\times4\) Mueller matrix and the sequence dimension representing the Fourier harmonic orders. Unlike conventional ViT tokenization, each token in the proposed  Fourier-series ViT (F-ViT) represents the complete Mueller-matrix spectral signature at a given harmonic order by jointly projecting into a single token through a \(1\times1\) convolution. This operation can be interpreted as a learnable cross-element projection that fuses the polarization information carried by different Mueller matrix elements before attention-based interactions are established across harmonic orders. To reduce sensitivity to the choice of angular reference frame, we further introduce a cyclic-shift augmentation before Fourier-series extraction. A circular shift of the angular sequence induces a phase shift in the Fourier coefficients while preserving their harmonic magnitudes and frequency content. This augmentation therefore encourages the model to remain robust to changes in the absolute angular origin while retaining sensitivity to the relative phase relationships among Mueller matrix elements.

The resulting token sequence, augmented with learnable positional embeddings, is processed by \(L\) pre-normalized Transformer encoder layers. Each layer incorporates LayerScale \cite{touvron2021} and stochastic depth (DropPath) \cite{huang2016deep}, with the latter applied using a linearly increasing drop rate across the network. These design choices improve optimization stability and regularization for the relatively small and highly structured Fourier-domain input. Through multi-head self-attention (MHSA), representations associated with different harmonic orders are adaptively integrated, enabling the model to capture inter-frequency and inter-element couplings governed by the underlying cascaded complex polarization response. The output corresponding to the class token from the final encoder layer is subsequently passed through an multilayer perceptron (MLP) classification head to obtain the predicted class probabilities. By jointly exploiting Fourier-domain harmonic structure, cross-element coupling, and robustness to angular reference shifts, F-ViT provides an effective representation for distinguishing subtle polarization signatures associated with different multilayer configurations, as illustrated in Fig.~\ref{fig.vit}.

% A detailed description of the patch embedding, positional encoding, and Transformer encoder formulation follows the standard ViT architecture and is provided in the Appendix.

% \begin{figure}[H] % [t] 表示图像浮动位置（t 表示顶部）
% \centering % 图像居中
% \includegraphics[width=1\textwidth]{images/Vit.png} % 使用新文件名，避免空格
% \caption{The architecture of fourier-series Vision transformer (fvit).} % 图像标题
% \label{fig. vit} % 图像标签，用于引用
% \end{figure}

% Another similar approach is to design frequency-domain signal computation during network learning. This group includes but is not limited to designs inspired by GFnet, Wavelet vit, and SpectFormer. These methods often employ a parameterized time-frequency-time learning module to continuously extract frequency-domain signals permeated by a parameterized mask called global filter module (GF module). Time-frequency transforms include but not limit to discrete Fourier transforms and wavelet transforms. GFnet uses a GF module to replace the attention mechanism, while Wavevit and SpectFormer alternate between GF and attention modules (with a progressive design in the number of layers, embedding dimensions, and number of multi-heads).

% Although different models have their own advantages and disadvantages in design, the application of frequency domain signal extraction in different structures can fully demonstrate its importance in feature extraction; at the same time, the comparison of GFnet with other models can verify the necessity of the attention mechanism.

\subsection{Physical-parameter inversion based on the Fourier-series representation}

Leveraging the Fourier-series representation, Mueller-matrix operations
can be extended naturally to arbitrary multilayer polarization systems
through matrix multiplication. For two $4\times4$ Fourier-represented
Mueller matrices, $\mathbf{A}$ and $\mathbf{B}$, the elements of their
product $\mathbf{C}$ are given by
\begin{equation}
C_{ij}(\theta)
=
\sum_{l=0}^{3}
A_{il}(\theta)B_{lj}(\theta),
\label{eq:CoefficientMulti}
\end{equation}
where $A_{il}(\theta)$ and $B_{lj}(\theta)$ denote the corresponding
Fourier-series expansions of the matrix elements. The multiplication
can be evaluated analytically using standard trigonometric product
identities, through which products of sine and cosine basis functions
are converted into sums of harmonics. Terms of equal harmonic order are
then collected to obtain the Fourier representation of the cascaded
Mueller matrix. The operation defined in Eq~(\ref{eq:CoefficientMulti}) provides a systematic mechanism for
propagating the Fourier-domain representation from individual optical
components to arbitrary multilayer configurations. An example involving
two linear retarders with different physical parameters and
orientations is provided in Section S1.B of the Supplementary Material.

Furthermore, the Fourier representation bridges hierarchical structural classification and subsequent physical-parameter inversion. Once an angle-resolved Mueller matrix $\mathbf{M}_{\mathrm{seq}}$ is assigned to a specific configuration, its admissible layer sequence and parameter space, parameterized by the vector $\mathbf{x}$ of layer-wise retardances, diattenuations, and orientations, are substantially constrained. Because high-layer-count stacks can become underdetermined relative to the available independent Fourier features, we formulate the parameter inversion as a physics-regularized optimization problem:
\begin{equation}
\mathcal{L}_{\mathrm{total}}(\mathbf{x})
=
\underbrace{
\sum_{k\in\mathcal{K}}
w_k
\left\|
\mathcal{F}_k\!\left(\mathbf{M}_{\mathrm{seq}}\right)
-
\mathcal{F}_k\!\left[
\mathbf{M}_{\mathrm{pred}}(\mathbf{x})
\right]
\right\|_{\mathrm{F}}^2
}_{\mathcal{L}_{\mathrm{data}}(\mathbf{x})}
+
\underbrace{
\sum_{q=1}^{Q}
w_q\,
\mathcal{R}_q(\mathbf{x})
}_{\mathcal{L}_{\mathrm{phys}}(\mathbf{x})},
\label{eq:physics_regularized_loss}
\end{equation}
where $\mathcal{L}_{\mathrm{data}}(\mathbf{x})$ enforces Fourier-domain data fidelity and $\mathcal{L}_{\mathrm{phys}}(\mathbf{x})$ incorporates soft physical priors. In the first term, $\mathcal{F}_k(\cdot)$ is the Fourier-coefficient operator given in Eq.~(\ref{eq:element_feature_vector}) over the retained harmonic set $\mathcal{K}$, $\|\cdot\|_{\mathrm{F}}$ denotes the Frobenius norm across all Mueller elements, $\mathbf{M}_{\mathrm{pred}}(\mathbf{x})$ is the forward-modeled Mueller matrix, and $w_k \ge 0$ weights the $k$-th harmonic order. In the second term, $\mathcal{R}_q(\mathbf{x})$ encodes the $q$-th geometrical or material prior penalty ($q=1,\dots,Q$) with regularization weight $w_q \ge 0$. Imposing priors as soft penalties accommodates experimental deviations from idealized models when supported by the data.

\section{Experiments}
\subsection{Training and Evaluation of the Classification Model}

The classification task aims to infer the constituent configuration of a multilayer polarization system from its angle-resolved Mueller-matrix response. We initially considered experimentally measured nondepolarizing systems containing up to three polarization elements, which provide a controlled setting for evaluating whether configuration-dependent information can be recovered from the measured optical response.

To incorporate the periodic structure induced by sample rotation, we developed F-ViT as mentioned in Section \ref{sec:FVIT}. Each Mueller-matrix sequence is first transformed into the Fourier domain, and the resulting spectral coefficients are subsequently encoded by the transformer for classification. In contrast to learning directly from the sampled angular sequence, this formulation makes the harmonic structure of the rotational response explicitly accessible to the network. The following experiments evaluate whether this representation improves classification performance, optimization behavior, and the physical interpretability of the learned feature space.

\paragraph{Architecture Benchmark and Model Selection.}

We benchmarked F-ViT against a standard ViT and two architectures employing implicit frequency-domain feature processing, GFNet\cite{rao2021} and Wave-ViT\cite{yao2022wave}. All models were trained and evaluated using the same data partition and optimization protocol to ensure a controlled comparison. F-ViT exhibited faster initial convergence and achieved approximately 95\% accuracy on both the training and validation sets; detailed learning curves are provided in Supplementary Section 3.A and Fig.~S2.

These results indicate that explicitly parameterizing the angular Mueller-matrix response in the Fourier domain provides a more effective representation for the present classification task than learning the corresponding spectral structure implicitly. F-ViT also achieved the most favorable balance among classification accuracy, model complexity, and training cost and was therefore selected for the subsequent latent-space analysis and expanded-dataset experiments.

% \paragraph{Training protocol.} All samples were randomly divided into a training set (80\%) and a held-out set (20\%), stratified by the number of layers, with a fixed random seed of 2345. Models were trained with the AdamW optimizer (default weight decay) at a learning rate of $1\times10^{-5}$, using batch sizes of 32 for the 3-layer datasets, respectively, for at most 200 epochs. The learning rate followed a cosine schedule preceded by a 5-epoch linear warm-up. The training objective was a weighted sum of seven terms: cross-entropy (weight 1.5), focal loss (0.4), a top-1 margin ranking loss (0.08), an entropy term (0.01), a class-centre contrastive loss (0.05), a batch-all triplet loss (0.05) and a centre-orthogonality term (0.01); class imbalance was handled by inverse-frequency weighted sampling during training. The held-out set was used both to select the checkpoint with the highest accuracy (and for early stopping) and to report performance. We report Top-1 and Top-3 accuracy.

\paragraph{Training protocol} The dataset was partitioned into training and held-out subsets at an 8:2 ratio
using stratified sampling by layer count (fixed random seed 2345); the held-out
subset was used for early stopping, checkpoint selection, and reporting, as no
separate test split was held out. Models were optimized for up to 200 epochs with
Adaptive Moment Estimation with decoupled weight decay (AdamW) ($10^{-2}$) at an initial learning rate of
$1\times10^{-5}$ and a batch size of 32 for the three-layer dataset, using a
5-epoch linear warm-up (from $10^{-6}$) followed by cosine annealing \cite{xiong2020layer}. To address
class imbalance and enforce feature-space separability, we combined
inverse-frequency weighted sampling with a composite objective consisting of
classification losses (cross-entropy and focal loss), metric-learning constraints
(class-center contrastive and batch-all triplet losses), and regularization terms
(top-1 margin ranking, entropy, and center-orthogonality); the loss weights and
remaining hyperparameters (focal $\gamma$, contrastive temperature, triplet
margin, dropout) are given in Section S3.D of supplement 1. Training was stopped early
when held-out accuracy did not improve for 10 consecutive epochs, and the
checkpoint with the highest held-out accuracy was retained. We report both Top-1 and Top-3 accuracies: Top-1 accuracy serves as the primary benchmark for the 12-class task, while Top-3 accuracy provides a meaningful reference for deeper cascades.

% \paragraph{Training protocol} The dataset was partitioned into training and validation subsets at an 8:2 ratio using stratified sampling by layer count (fixed random seed). Models were optimized for up to 200 epochs using AdamW with an initial learning rate of $1 \times 10^{-5}$, governed by a 5-epoch linear warm-up followed by cosine annealing, and a batch size of 32 for the three-layer dataset. To address class imbalance and enforce feature-space separability, we employed inverse-frequency weighted sampling alongside a composite objective combining classification losses (cross-entropy and focal loss), metric-learning constraints (class-center contrastive and batch-all triplet losses), and regularization terms (top-1 margin ranking, entropy, and center-orthogonality); exact loss weights and default optimizer hyperparameters are detailed in Supplementary Section~\textcolor{red}{XX}. Early stopping and checkpoint selection were guided by validation accuracy, and classification performance is evaluated using Top-1 and Top-3 accuracies.

\paragraph{Classification Performance on Latent-Space}

To examine whether the network learned physically meaningful representations, we applied t-distributed stochastic neighbor embedding (t-SNE)~\cite{van2008visualizing} to the layer-normalized classification-token embeddings entering the 12-class classification head of the model trained on structures with up to three layers. The embeddings were extracted from the checkpoint with the highest held-out accuracy for the 20\% validation samples, and no standardisation or dimensionality reduction was applied beforehand. We used the scikit-learn implementation with perplexity 30, learning rate 200, PCA initialisation, the default 1000 optimisation iterations (early exaggeration 12, Euclidean metric, Barnes--Hut approximation), and random seed 42; this seed only affects the layout of the visualisation and is independent of the data-split seed (2345) used for training. The t-SNE projection is used only as a qualitative visualization and does not enter model training or quantitative evaluation. 

% To examine whether the network learned physically meaningful representations, we applied t-distributed stochastic neighbor embedding (t-SNE)~\cite{van2008visualizing} to the feature vectors extracted immediately before the final linear classification layer. The t-SNE projection is used only as a qualitative visualization and does not enter model training or quantitative evaluation. [Report the t-SNE perplexity, learning rate, iteration count, initialization, random seed, and the number of projected samples.]

\begin{figure}[htbp]
    \centering
    \begin{subfigure}[b]{0.49\textwidth}
        \centering
        \includegraphics[width=\textwidth]{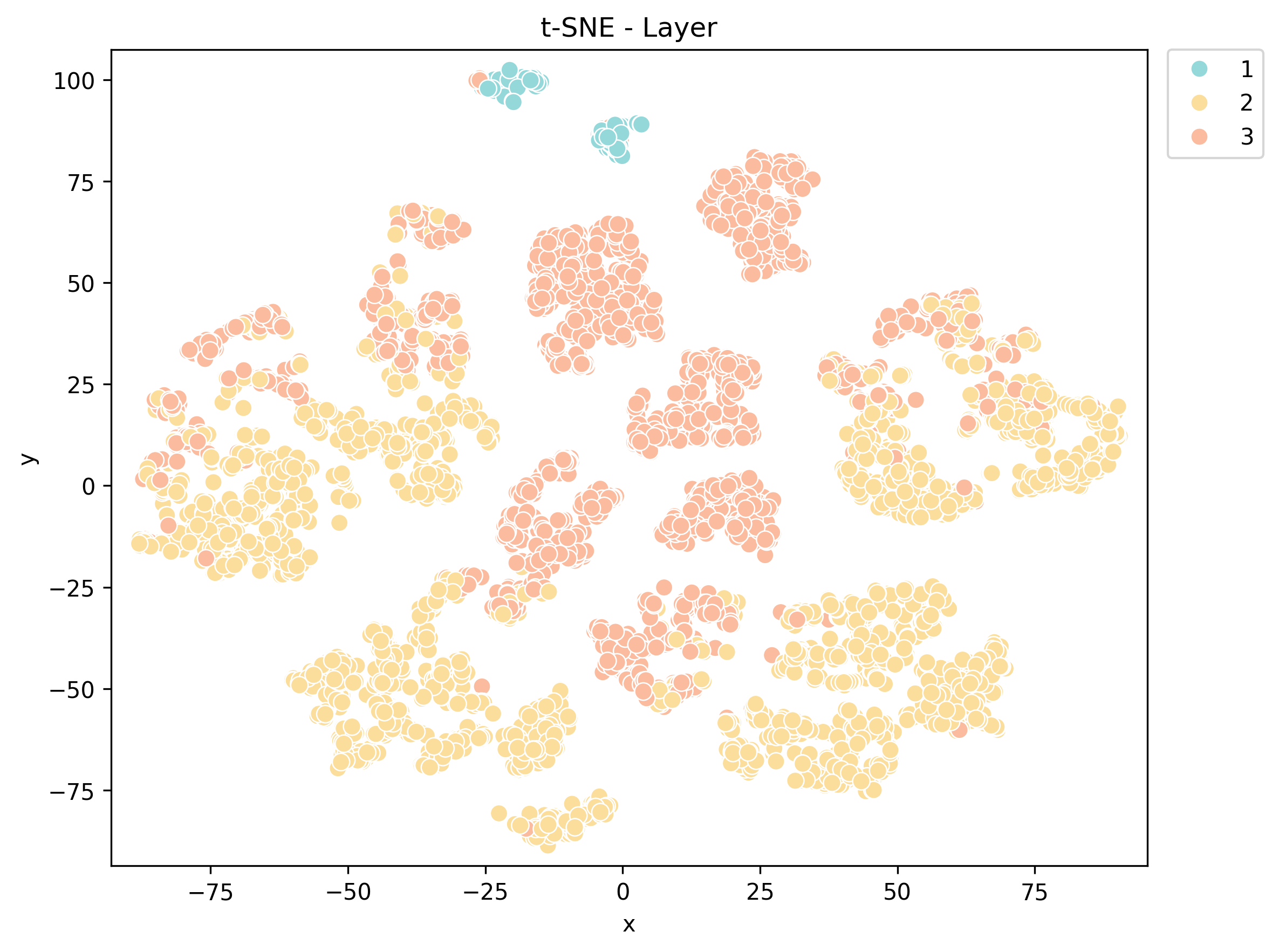}
        \caption{t-SNE embedding colored by number of layers}
        \label{fig:tsne_layer}
    \end{subfigure}
    \hfill
    \begin{subfigure}[b]{0.49\textwidth}
        \centering
        \includegraphics[width=\textwidth]{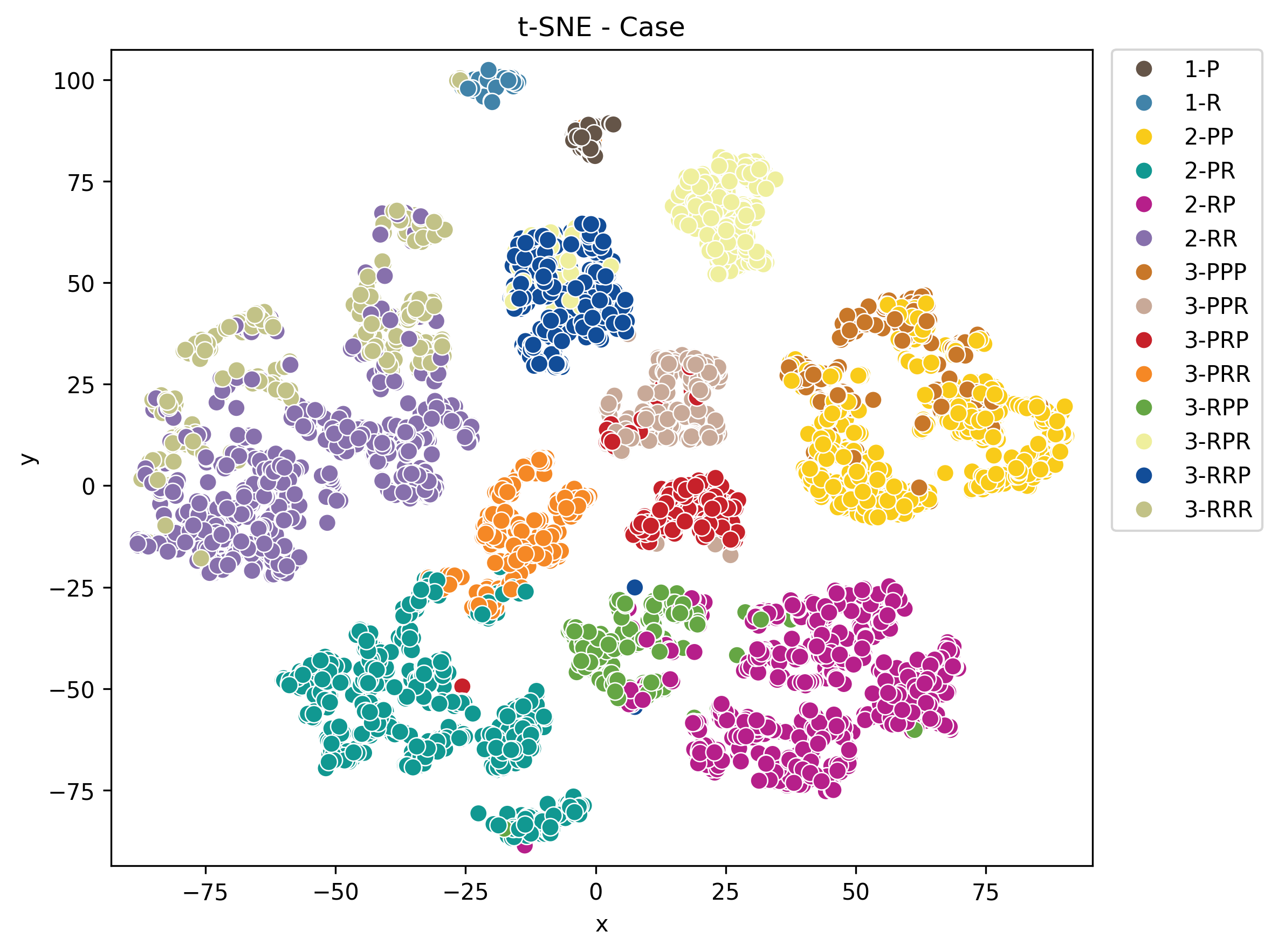}
        \caption{t-SNE embedding colored by structural case type}
        \label{fig:tsne_case}
    \end{subfigure}
    \caption{t-SNE visualization of the Fourier-domain features extracted from angle-resolved Mueller matrix sequences. (a) shows clustering by number of layers; (b) shows clustering by case labels. Clear separation in both subfigures demonstrates that the extracted frequency features effectively encode structural information. Note that the axes (x, y are t-SNE Dimension 1 and 2) represent dimensionless non-linear embedding coordinates.}
    \label{fig:tsne}
\end{figure}

Because the representational capacity of F-ViT had not yet been established, we performed the latent-space analysis using the best-performing model trained on $L_3$. Compared with the expanded datasets, $L_3$ contains fewer configuration classes and therefore provides a more interpretable setting for examining whether the learned representation captures physically meaningful decision boundaries. On the validation set of 61,280 samples, F-ViT achieved a top-1 accuracy of 95.18\% for fine-grained configuration classification and 93.62\% for layer-number classification. Consistent with these results, Fig.~\ref{fig:tsne_layer} shows separation among the layer-number classes, whereas Fig.~\ref{fig:tsne_case} reveals distinct manifolds for most configuration classes. The 5\% residual errors are not distributed uniformly across the label space. As detailed by the confusion matrix in Supplementary Section 3.B, they are concentrated primarily between the physically related RR and RRR classes and between the PP and PPP classes, where R and P denote linear retarder and linear diattenuator respectively. This structured confusion suggests that part of the classification error originates from limitations in physical identifiability.

The ambiguity between PP and PPP can be traced partly to normalization of the Mueller matrices. For cascaded diattenuating elements, absolute throughput contains information about the number of layers. Normalizing the Mueller matrix by the incident-intensity term removes this scale information and retains only the relative polarization transformation. Configurations that differ mainly through cumulative attenuation can therefore become difficult to distinguish in the normalized measurement space. The RR--RRR ambiguity is more fundamental. At a fixed wavelength, a cascade of ideal lossless retarders produces a net elliptical retarder. Equivalently, the physical ambiguity making the inverse mapping from the measured transformation to the number and parameters of the constituent layers non-unique. The observed RR--RRR confusion should therefore be interpreted as evidence of intrinsic non-identifiability under the present measurement conditions. A detailed analysis of the ambiguity between $\mathrm{RR}$ and $\mathrm{RRR}$ configurations is provided in Section~S1.C of Supplement~1.

\begin{figure}[H]
    \centering
    \includegraphics[width=0.8\textwidth]{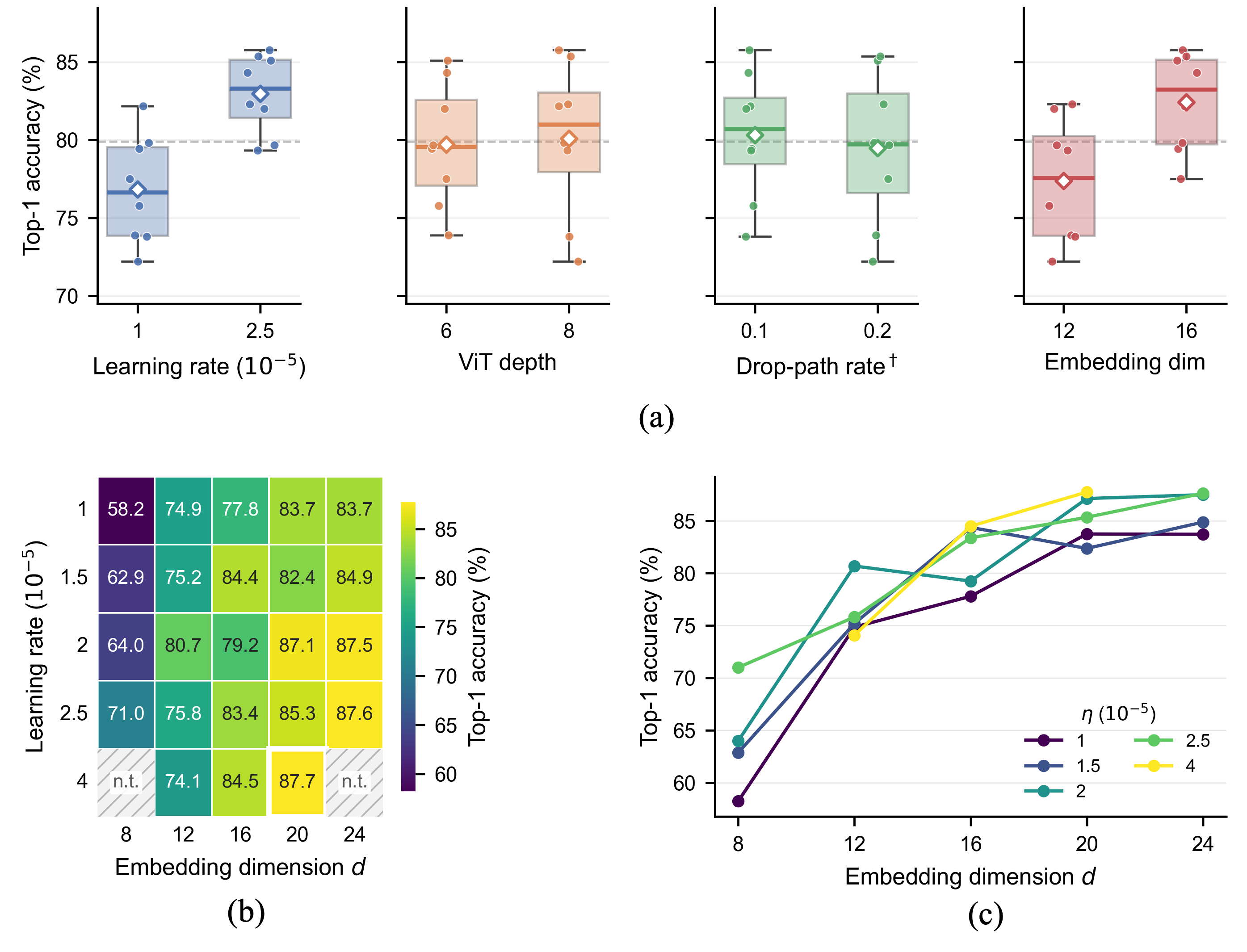}
    \caption{Two-stage hyperparameter search on $L_5$. (a) ~Stage~1: marginal effects of learning rate, transformer depth, drop-path rate and embedding dimension in a two-level factorial screen ($n=16$); boxes show the interquartile range, the line the median, the diamond the mean, and the dashed line the grand mean. (b)--(c)~Stage~2: refinement over learning rate $\eta$ and embedding dimension $d$ at $D=8$ and $p=0.1$ ($n=23$ distinct configurations): (b)~held-out Top-1 accuracy, with the highest value outlined in white and untested combinations hatched and marked n.t.; (c)~Top-1 accuracy versus $d$ for each $\eta$. $^\dagger$Drop-path was not varied in effect in Stage~1, so its two settings act as replicate runs.}
    \label{fig:two_stage_search}
\end{figure}
% \subsubsection{Classification on Extended Dataset}
% To further examine the applicability of the proposed classification framework on more realistic scenarios, we extended the evaluation to more complex cases, which contains up to four- and five-layers nondepolarizing systems. Here, $L_n$ denotes a dataset covering multilayer systems with up to $n$ layers, and the three datasets satisfy $L_3 \subset L_4 \subset L_5$. This experiment primarily aims to examine whether the proposed framework can be extended to the larger configuration space and, importantly, to identify a practical model configuration that provides sufficiently accurate classification performance on the most complex dataset.

\paragraph{Generalization to Expanded Configuration Spaces}

To further examine the applicability of the proposed classification framework on more realistic scenarios, we next evaluated the scalability of F-ViT on nondepolarizing systems containing up to four and five layers. Let $L_n$ denote the dataset containing all considered configurations with no more than $n$ layers; the datasets are nested such that $L_3 \subset L_4 \subset L_5$. For an $n$-layer non-depolarization stack, excluding sequences with three consecutive identical layers ($\mathrm{PPP}$ or $\mathrm{RRR}$) restricts the $2^n$ combinations to $a_n = 2, 4, 6, 10,$ and $16$ admissible sequences for $n = 1, \dots, 5$ (governed by $a_n = a_{n-1} + a_{n-2}$). Defining the $L_n$ classification task over all admissible architectures with up to $n$ layers ($\sum_{k=1}^{n} a_k$) therefore yields $12$, $22$, and $38$ distinct classes for $L_3$, $L_4$, and $L_5$, respectively.

Increasing $n$ expands both the number of classes and the diversity of physically similar transformations. These experiments were designed to quantify the degradation associated with this expanded configuration space and to identify a model capacity suitable for the most challenging $L_5$ task. Progressive fine-tuning across the nested spaces $L_3\subset L_4\subset L_5$ (details provided in S3.C of supplement 1) was used only as a baseline. Although it transferred all weights without re-initialization, accuracy decreased from 96.4\% on $L_3$ to 81.5\% on $L_5$ and also degraded on earlier subsets, indicating that the capacity of the baseline configuration, rather than the transfer procedure itself, limits performance on larger and denser label spaces. We therefore optimize model capacity and training hyperparameters in the following.

Starting from the \(L_5\) baseline of 81.5\%, a two-stage hyperparameter search substantially improved the held-out top-1 accuracy to 85.7\% after Stage~1 and to 87.7\% after Stage~2 (top-3: 98.6\%), yielding a net gain of 6.2 percentage points (Fig.~\ref{fig:two_stage_search}). This improvement confirms that the performance bottleneck of the baseline was primarily due to constrained model capacity and suboptimal optimization. In the Stage~1 two-level factorial screen (Figs.~\ref{fig:two_stage_search} (a)), the embedding dimension \(d\) and the learning rate \(\eta\) emerged as the dominant factors. Raising \(\eta\) from \(1.0\) to \(2.5\times10^{-5}\) increased the mean accuracy by approximately 6 percentage points, and increasing \(d\) from 12 to 16 by about 5 percentage points. In contrast, variations in network depth (\(D=6, 8\)) and drop-path rate (\(p=0.1, 0.2\); acting as a replicate run) differed by well under 1 percentage point. Consequently, \(D\) and \(p\) were fixed at 8 and 0.1, while \(d\) and \(\eta\) were refined in Stage~2. The Stage~2 refinement (Figs.~\ref{fig:two_stage_search} (b,c)) revealed that model capacity is the primary limiting factor. Averaged over learning rates, the top-1 accuracy scaled monotonically with \(d\), rising from 64.0\% at \(d=8\) to 76.1\%, 81.9\%, and 85.3\% at \(d=12, 16,\) and \(20\), before saturating at 85.9\% for \(d=24\). The learning rate also proved effective but showed diminishing returns once sufficient capacity was provided. While increasing \(\eta\) from \(1.0\) to \(4.0\times10^{-5}\) raised the mean accuracy from 75.7\% to 82.1\%, its benefit became marginal for \(d \ge 20\). At \(d \ge 20\) and \(\eta \ge 2\times10^{-5}\), all five tested configurations achieved 85.3--87.7\%, with the maximum (87.7\%) at \(d=20\) and \(\eta=4\times10^{-5}\). Because the differences among the top configurations (87.5--87.7\%) are comparable to the run-to-run variation, we define \(d \approx 20\)--\(24\) and \(\eta \ge 2\times10^{-5}\) as a performance plateau rather than a single optimum. Note that these accuracies were obtained from single runs and evaluated on the same held-out split used for ranking.

\subsection{Instrumentation and Materials}

\subsubsection{Instrument: Mueller microscope}

\begin{figure}[H] % [t] 表示图像浮动位置（t 表示顶部）
\centering % 图像居中

\includegraphics[width=0.9\textwidth]{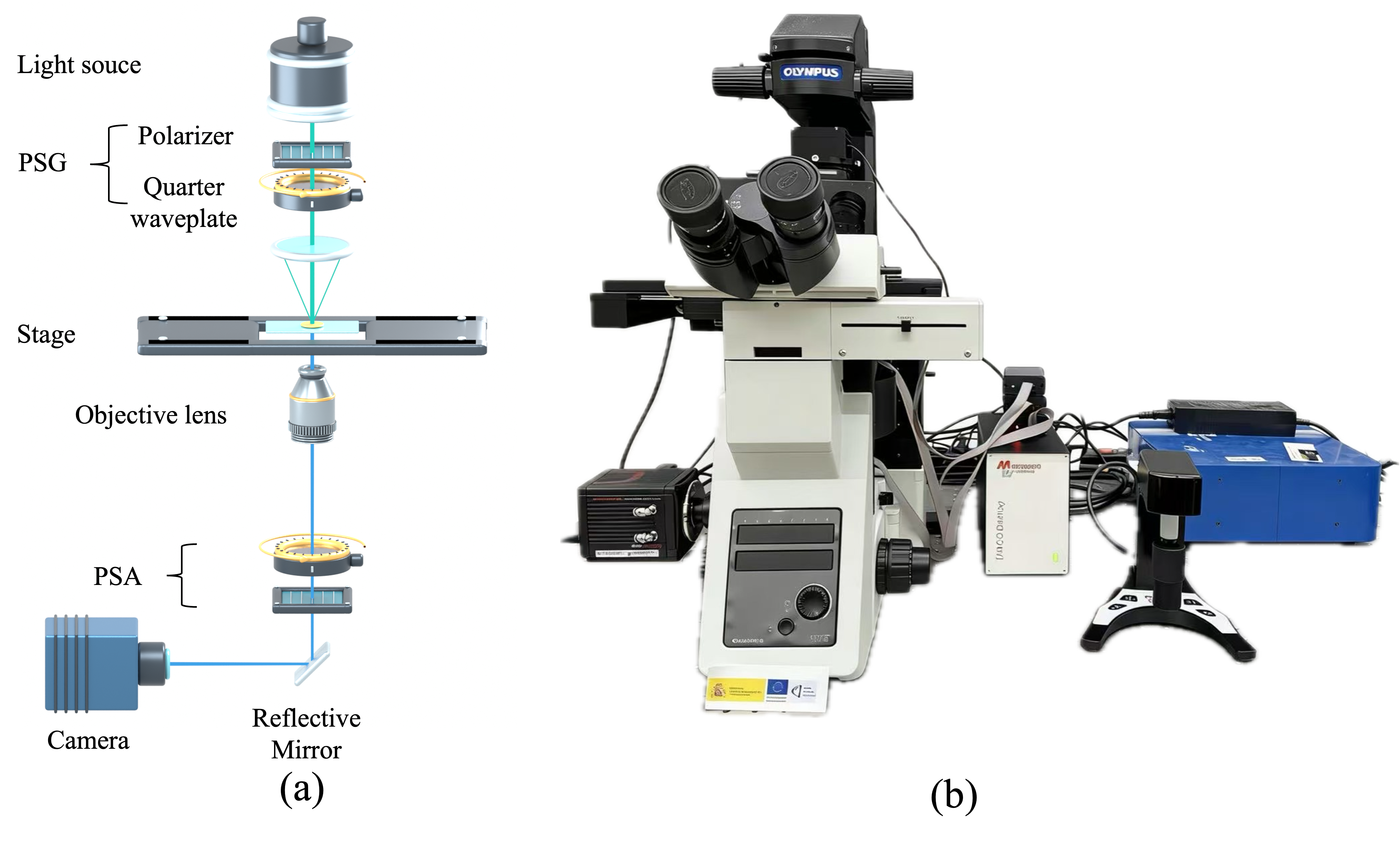} % 使用新文件名，避免空格
\caption{Schematic and photograph of the home-built polarimetric microscope. (a) Optical layout showing the transmission-mode light path from the LED source through the polarization state generator (PSG), sample stage, objective lens, and  polarization state analyzer (PSA), before being captured by the CMOS camera. (b) Home improved Mueller matrix microscopic system.}
\label{fig:instrument}
\end{figure}

% \begin{figure}[htbp] % [t] 表示图像浮动位置（t 表示顶部）
% \centering
% \begin{minipage}[b]{0.55\textwidth} % 设置左边部分宽度
%     \centering
%     \includegraphics[width=\textwidth]{images/System.png} % 左侧图像
%     \caption{Optical path of home-improved \\Mueller Microscopy} % 左侧图像标题
%     \label{fig. instrument} % 左侧图像标签，用于引用
% \end{minipage} 
% \hfill % 设置空白区域以分隔左右部分
% \begin{minipage}[b]{0.38\textwidth} % 设置右边部分宽度
%     \centering
%     \includegraphics[width=\textwidth]{images/real_images.jpeg} % 右侧图像
%     \caption{Unknown optical elements inside rotating \\ cage when conducting experiments.} % 右侧图像标题
%     \label{fig.right} % 右侧图像标签，用于引用
% \end{minipage}
% \end{figure}

% Fig.\ref{fig:instrument}(a) shows the schematic setup of the home-improved polarimetric microscopy based on Olympus IX73 system with 4 Polarization-fit objective lenes (Olympus UPlanFL N 10x and 20x, 40x and 60x) at low numerical aperture (NA=0.3, 0.5, 0.65 and 0.7). A solid-state LED light source (Iberoptics, Bluebox) was expanded with an aspheric condenser len (Thorlabs, ACL5040U-DG6). 

% Both of PSG and PSA are consist of a linear polarizer (Thorlabs, visible wire grid polarizers, WP50L-vis) and two liquid crystal variable retarder (Thorlabs, Half-wave Liquid crystal variable retarders, LCC1611-A). Different polarized states will be generated or analyzed by sending different voltages via LC controller (Thorlabs, K-cube, KLC101). The polarimetric signal passed through the sample to be observed, and reached a digital CMOS camera (Hamamatsu, C13440-20CU). 

Figure~\ref{fig:instrument} presents the schematic configuration of the home-built polarimetric microscope, which was constructed on an Olympus IX73 platform and accommodates four polarization-compatible objective lenses (Olympus UPlanFLN $10\times$ and $20\times$, and LUCPLFLN $40\times$ and $60\times$, with numerical apertures of 0.3, 0.5, 0.65, and 0.7, respectively). Illumination at wavelengths of 470, 554, 630, and 745~nm was provided by a solid-state LED source (Iberoptics, Bluebox) and expanded through an aspheric condenser lens (Thorlabs, ACL5040U-DG6). The polarization state generator (PSG) and polarization state analyzer (PSA) share an identical configuration, each comprising a linear polarizer (Thorlabs, visible wire-grid polarizer, WP50L-VIS) and a home-assembled rotating retarder (Thorlabs, achromatic half-wave plate, AQWP10M-580) actuated by a rotation motor (Pacific Laser Equipment, RSC-103E). By applying distinct control voltages through a dedicated motor controller (Pacific Laser Equipment, DSP-21, RoHS-compliant), a series of well-defined polarization states could be generated at the PSG and subsequently resolved at the PSA. After passing through the sample, the polarized light was captured by a digital CMOS camera (Hamamatsu, C13440-20CU). The entire acquisition sequence was orchestrated by a custom-developed LabVIEW program, and system performance was validated against commercial polarimeters (Thorlabs, PAX1000VIS/M and PAX1000IR1/M). Wavelength-resolved calibration of the PSG and PSA further confirmed that the condition numbers of both modules remained below~4 across all the wavelengths examined, indicating robust measurement sensitivity throughout the operating spectral range.

% Figure \ref{fig:instrument} shows the schematic setup of the home-improved polarimetric microscopy based on Olympus IX73 system with 3 Polarization-fit objective lenes (Olympus UPlanFLN 10x,20x and  LUCPLFLN 40x,60x, with NA equal to 0.3, 0.5, 0.65 and 0.7 respectively). A solid-state LED light source (Iberoptics, Bluebox) was expanded with an aspheric condenser lens (Thorlabs, ACL5040U-DG6). Both of PSG and PSA are consist of a linear polarizer (Thorlabs, visible wire grid polarizers, WP50L-vis) and self-assemble rotated retarder (Thorlabs, Achromatic Half-Wave Plate, AQWP10M-580) with rotating motor (Pacific Laser Equipment, RSC-103E). Different polarized states will be generated or analyzed by sending different voltages via Motor control (Pacific Laser Equipment, DSP-21 Motor Controller RoHs). The polarimetric signal passed through the sample to be observed, and reached a digital CMOS camera (Hamamatsu, C13440-20CU). All the controllable signals are sent by an imploded LabVIEW program and the system has been well calibrated by using commercial polarimeters (Thorlabs, PAX1000VIS/M and PAX1000IR1/M). The PSG and PSA components of the system have been calibrated at different wavelengths, and the condition numbers of all the PSG and PSA at three visible light wavelengths are less than 4. 

% All the controllable signals are sent by an imploded LabVIEW program and the system has been well calibrated by using commercial polarimeter (Thorlabs, PAX1000VIS/M). 

\subsubsection{Experimental Samples: Multilayer Polarization Assemblies and DDLC Cells}
\label{sec:materials}

\begin{figure}[H]
    \centering
    \includegraphics[width=0.8\textwidth]{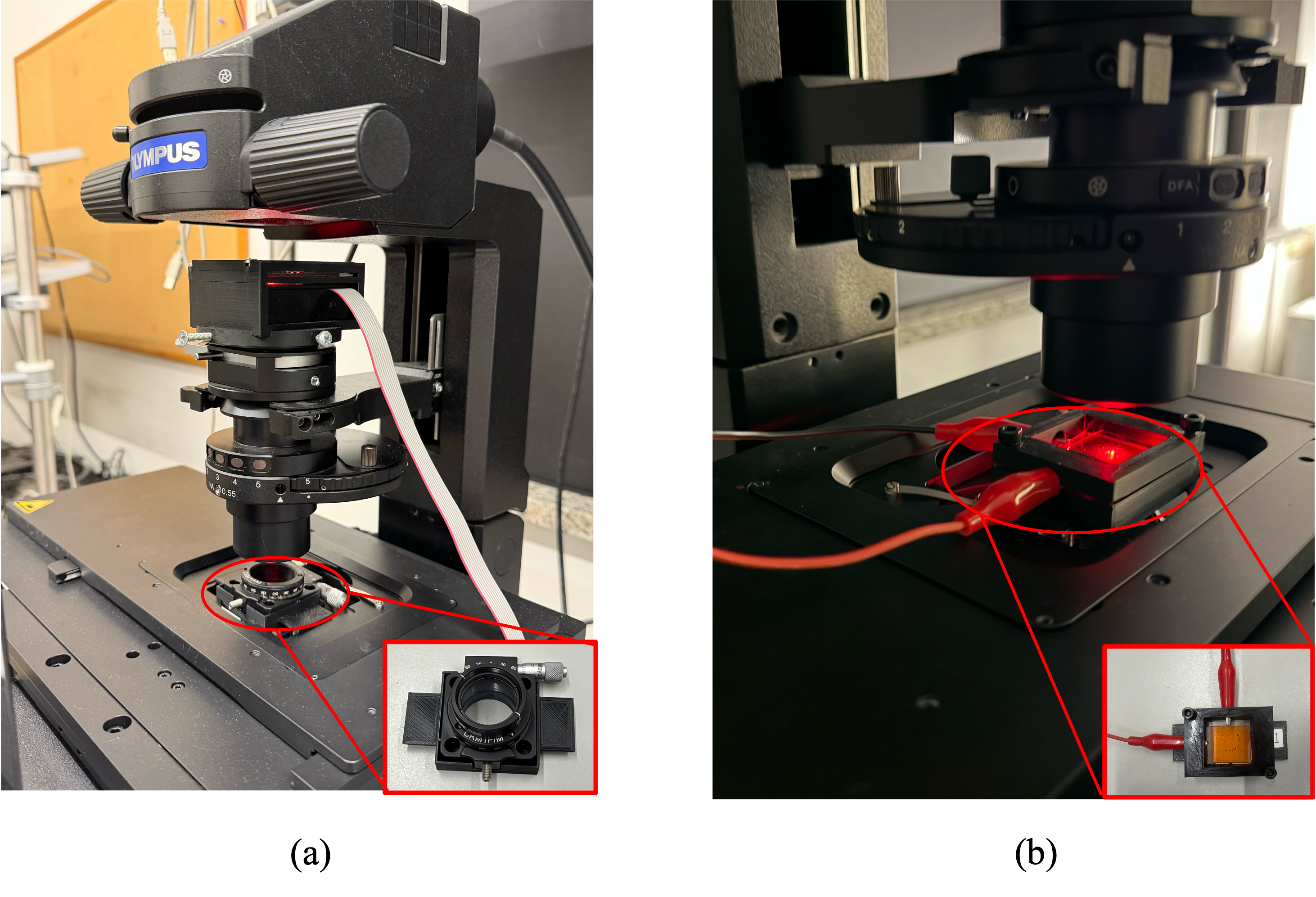}
    \caption{Experimental samples used to evaluate the classification model trained on simulated data. (a) Precision rotation cage mount (Thorlabs CRM1PT) containing up to three commercial polarization elements. The inset shows a representative randomly assembled multilayer configuration. The element types and stacking order were recorded as ground-truth labels, whereas the relative orientations and initial rotation angle were randomized. (b) DDLC cell installed in one of 16 custom-fabricated holders that fixed the sample at uniformly spaced angular positions. The inset illustrates the measurement geometry, which was consistent with that used for the commercial-element assemblies.}
    \label{fig:samples}
\end{figure}

To evaluate the sim-to-real transferability of the classification model, we constructed two complementary groups of experimental samples. The first group comprised multilayer assemblies of commercial polarizers and wave plates with known compositions and stacking sequences, providing controlled ground-truth labels for quantitative classification. The second group consists of a liquid crystal variable retarder (LCVR) fabricated via photoalignment applied to DDLC cells\cite{moya2025polarimetric}. The DDLC consists of a mixture of E7 liquid crystal and Methyl Red (MR) azo dye, both of which are anisotropic materials. The E7 exhibits birefringence, while the MR displays diattenuation depending on the wavelength of the incident light (see the supplementary material for more information regarding the absorption spectrum). Consequently, these devices function as tunable retarders and exhibit wavelength-dependent diattenuation, demonstrating a polarization response that is dependent on both the applied voltage and the incident light, providing a more complex test beyond the discrete configurations represented by the commercial elements.

\paragraph{Multilayer polarization assemblies.}

The controlled validation samples were assembled in a precision rotation cage mount (Thorlabs CRM1PT), as shown in Fig.~\ref{fig:samples}(a), and characterized under \SI{630}{nm} illumination. Each sample contained a random combination of commercial linear polarizers (Thorlabs LPVISE100-A) and quarter-wave plates designed for operation near \SI{633}{nm} (Thorlabs WPQ10E-633). The mount accommodated up to three polarization elements. For each assembly, the element types and stacking sequence were recorded and used as the ground-truth configuration label. The relative orientation between adjacent elements and the initial azimuthal angle of the complete assembly were randomized to prevent the classifier from relying on a fixed angular reference.

\paragraph{Dye-doped liquid-crystal cells.}

In Fig.~6(b), the DDLC was characterized across 16 azimuthal orientations mounted in custom 3D-printed angular holders, with its principle and measuring details provided in Section S4 of supplement 1. Considering the DDLC's diattenuation effects, we characterised the device at two wavelengths: 630 nm, where the MR shows negligible absorption, and 554 nm, where it shows strong absorption. At red wavelengths, the device polarization response is characteristic of an LCVR, and at shorter wavelengths, we must add diattenuation effects to its behaviour. So, in theory, we can simplify the device as two polarizers in the cell surfaces, and a mixture of a linear retarder and diattenuator in the bulk of the DDLC.
In order to study both situations, we characterized the device as a function of the applied voltage for 630 nm and 554 nm. The LC device was addressed using a bipolar square waveform (with no DC term as usual in nematic LC cells to avoid ionic impurities at the ITO electrodes, thus avoiding degradation) at 500 Hz with a peak-to-peak voltage amplitude varied from 0 to 5 volts in increments of 0.5 V.

\subsection{Results}
\label{sec:validation}

The classification and parameter-inversion models were trained primarily using simulated Mueller matrices generated from ideal cascaded optical elements. Their applicability to measured data must therefore be established independently, because experimental Mueller matrices are affected by detector noise, calibration uncertainty, component tolerances, parasitic reflections, and other nonidealities that are not fully represented in the forward simulations. As described in Sec.~\ref{sec:materials}, experimental validation was performed using two complementary sample groups: multilayer polarization assemblies and Dye-doped liquid-crystal cells. The results of former quantitatively assesses the accuracy of model inference and the error in parameter decoupling, whereas the latter quantitatively evaluates the model's predictive capability under more complex conditions and the physical plausibility of the extracted parameters under different volatges.

% Although the classification network achieves high accuracy on noise-free simulated data, its generalization to experimentally measured Mueller matrices requires independent validation, since experimental measurements inevitably contain noise, instrumental imperfections, and physical effects that are not fully captured by the idealized simulations.

% As described in Sec.~\ref{sec: Materials}, two types of experimental samples were selected for validation. First, non-depolarizing systems containing up to three layers were used for quantitative validation of the classification performance of the network trained on the three-layer dataset, as well as the accuracy of the corresponding physical-parameter decoupling. Second, DDLC samples were employed for qualitative validation, providing a more complex physical system in which to assess the applicability and physical plausibility of the proposed method for classifying more complex polarization configurations.

\subsubsection{Multilayer polarization assemblies}

\paragraph{Configuration classification.}

% \paragraph{Strcture prediection}
Across the measured test samples, which cover 14 configurations with an equal number of samples (and thus equal weight) per configuration, the proposed framework achieved an overall configuration-classification accuracy of 86.15\%, computed as the mean of the per-configuration accuracies. The reduction relative to the simulation results was strongly configuration dependent rather than uniform across the class space. The largest ambiguity occurred for configurations containing multiple retarders. In particular, PRR samples were correctly classified in 37.75\% of the evaluated cases, while 31.77\% were assigned to PR. Similarly, the accuracy for PRP was 57.21\%, with 42.54\% of the samples classified as PPR. The errors might stem from component tolerances (deviations from the nominal retardance or diattenuation perturb). Part of the ambiguity is also intrinsic to the inverse problem. Within the investigated parameter ranges, distinct layer sequences can generate similar net Mueller transformations. This effect is particularly pronounced for cascaded retarders.

\paragraph{Parameter inversion}

For each experimental sample, the configuration with the highest predicted probability across its angle-resolved measurement sequence was selected as the structural model for parameter inversion, so as to mitigate the effect of misclassified measurement points. All experimental samples were retained to avoid selection bias. Once the configuration was fixed, its layer-wise parameters were estimated by minimizing the data-consistency loss in the Fourier domain. No sample-specific priors or additional regularization terms were introduced.

\begin{table}[htbp]
\centering
\caption{Layer-resolved physical parameters recovered from the experimentally measured Mueller matrices. Each entry lists the recovered parameter followed in parentheses by its absolute deviation from the reference value ($\gamma_{\mathrm{nom}}=10^\circ$ for polarizers and $\phi_{\mathrm{nom}}=90^\circ$ for retarders).}
\label{tab:physical_params}
\renewcommand{\arraystretch}{1.15}
\setlength{\tabcolsep}{7pt}
\resizebox{\textwidth}{!}{%
\begin{tabular}{cccc}
\toprule
\textbf{Configuration} & \textbf{Layer 1 (abs.\ error)} & \textbf{Layer 2 (abs.\ error)} & \textbf{Layer 3 (abs.\ error)} \\
\midrule
P   & $\gamma_1=8.29^\circ\;(1.71^\circ)$  & -- & -- \\
R   & $\phi_1=90.54^\circ\;(0.54^\circ)$   & -- & -- \\
\midrule
PP  & $\gamma_1=10.97^\circ\;(0.97^\circ)$ & $\gamma_2=10.74^\circ\;(0.74^\circ)$ & -- \\
PR  & $\gamma_1=9.26^\circ\;(0.74^\circ)$  & $\phi_2=88.13^\circ\;(1.87^\circ)$   & -- \\
RP  & $\phi_1=92.98^\circ\;(2.98^\circ)$   & $\gamma_2=11.41^\circ\;(1.41^\circ)$ & -- \\
RR  & $\phi_1=82.44^\circ\;(7.56^\circ)$   & $\phi_2=85.68^\circ\;(4.32^\circ)$   & -- \\
\midrule
PPP & $\gamma_1=11.28^\circ\;(1.28^\circ)$ & $\gamma_2=11.16^\circ\;(1.16^\circ)$ & $\gamma_3=11.24^\circ\;(1.24^\circ)$ \\
PPR & $\gamma_1=9.72^\circ\;(0.28^\circ)$  & $\gamma_2=11.07^\circ\;(1.07^\circ)$ & $\phi_3=90.44^\circ\;(0.44^\circ)$ \\
PRP & $\gamma_1=11.02^\circ\;(1.02^\circ)$ & $\phi_2=85.52^\circ\;(4.48^\circ)$   & $\gamma_3=10.72^\circ\;(0.72^\circ)$ \\
PRR & $\gamma_1=11.75^\circ\;(1.75^\circ)$ & $\phi_2=86.45^\circ\;(3.55^\circ)$   & $\phi_3=87.94^\circ\;(2.06^\circ)$ \\
RPP & $\phi_1=90.72^\circ\;(0.72^\circ)$   & $\gamma_2=11.53^\circ\;(1.53^\circ)$ & $\gamma_3=10.10^\circ\;(0.10^\circ)$ \\
RPR & $\phi_1=89.60^\circ\;(0.40^\circ)$   & $\gamma_2=11.07^\circ\;(1.07^\circ)$ & $\phi_3=87.77^\circ\;(2.23^\circ)$ \\
RRP & $\phi_1=89.25^\circ\;(0.75^\circ)$   & $\phi_2=90.46^\circ\;(0.46^\circ)$   & $\gamma_3=10.95^\circ\;(0.95^\circ)$ \\
RRR & $\phi_1=85.01^\circ\;(4.99^\circ)$   & $\phi_2=82.33^\circ\;(7.67^\circ)$   & $\phi_3=93.15^\circ\;(3.15^\circ)$ \\
\bottomrule
\end{tabular}%
}
\end{table}

As summarized in Table~\ref{tab:physical_params}, the recovered parameters were generally consistent with their nominal values for both single-element and multilayer assemblies. With the exception of the RR and RRR configurations, all layer-wise absolute deviations were below $5^\circ$. The largest deviations were observed for the first retarder in RR ($7.56^\circ$) and the second retarder in RRR ($7.67^\circ$). This degradation is consistent with the reduced identifiability of cascaded retarders, for which different combinations of layer-wise retardances and orientations can produce similar net Mueller transformations. Within the investigated experimental conditions, minimization of the Fourier-domain data-consistency loss recovered physically plausible layer-resolved parameters for systems containing up to three elements, without sample-specific priors or additional regularization. It is worth noting that the assemblies were constructed from a single type of linear polarizer and quarter-wave plate, rather than from elements with continuously adjustable intrinsic parameters. This constraint may reduce the ambiguity of the inverse problem and facilitate convergence toward physically plausible solutions. Overall, these experimental results demonstrate that the proposed framework can be applied to real multilayer polarization systems beyond simulated data. Despite some ambiguities in configuration classification, the framework successfully retrieves layer-resolved parameters, with most absolute deviations from the reference values below 3° (and all but one below 5°). These results support the effectiveness of the proposed structure-adaptive approach under experimental conditions.

\subsubsection{DDLC Cell}
\label{sec:ddlc_validation}

\begin{figure}[H]
\centering
\begin{subfigure}[b]{0.45\textwidth}
    \centering
    \includegraphics[width=\textwidth]{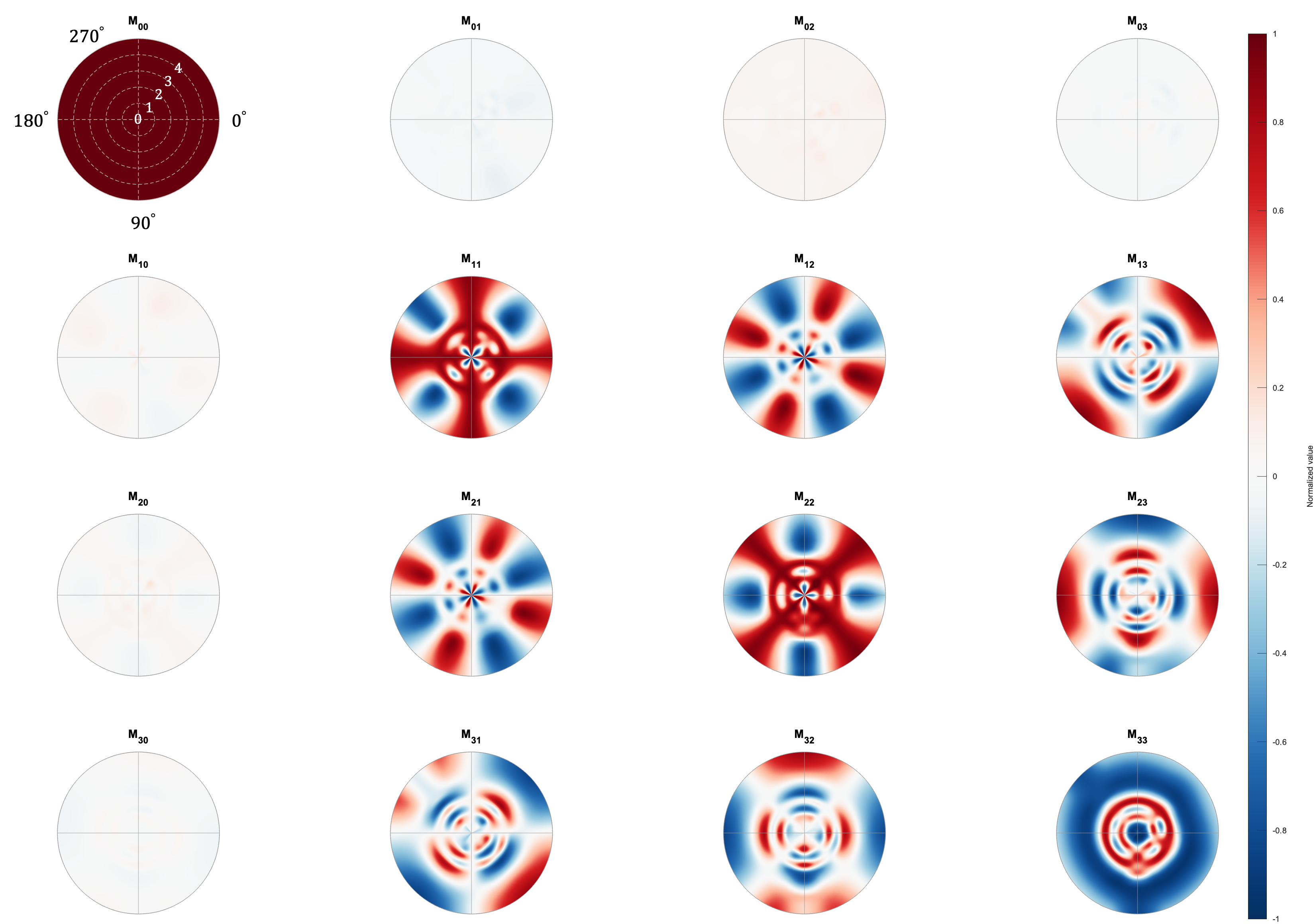}
    \caption{}
    \label{fig:conoscopy_630}
\end{subfigure}
\hfill
\begin{subfigure}[b]{0.45\textwidth}
    \centering
    \includegraphics[width=\textwidth]{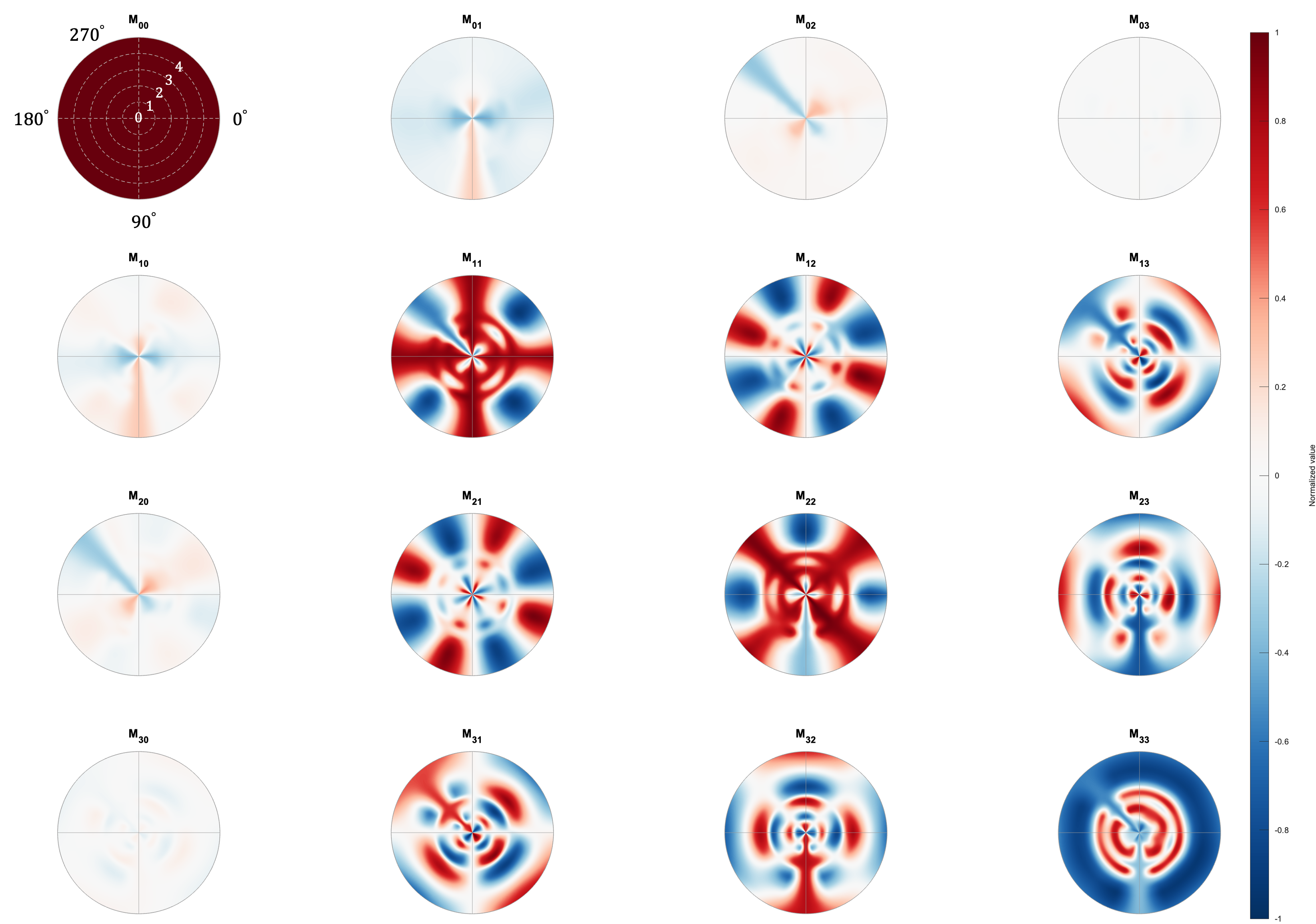}
    \caption{}
    \label{fig:conoscopy_554}
\end{subfigure}
\caption{Conoscopy-style representation of the experimentally measured 
Mueller matrix elements of the DDLC cell at (a) \SI{630}{nm} and (b) 
\SI{554}{nm}, plotted as a function of sample orientation (polar angle) 
and applied voltage (radial axis, 0--\SI{5}{V}).}
\label{fig:conoscopy}
\end{figure}

Because the DDLC response is strongly dispersive, the measurements acquired at \SI{630}{nm} and \SI{554}{nm} were analyzed independently. Figure~\ref{fig:conoscopy} shows the measured Mueller-matrix elements in a polar-map representation, where the azimuthal coordinate denotes sample orientation and the radial coordinate denotes applied voltage. This representation provides a compact visualization of the joint angular and voltage dependence of the polarization response. 

As illustrated in Fig.~\ref{fig:conoscopy_630}, the first-row and first-column elements associated with diattenuation and polarizance at \SI{630}{nm} \cite{goldstein2003}, $M_{01}$--$M_{03}$ and $M_{10}$--$M_{30}$, remain close to zero throughout the measured voltage and orientation ranges. The response is therefore predominantly retarding at this wavelength. The $3\times3$ submatrix, $M_{11}$--$M_{33}$, exhibits pronounced voltage-dependent radial fringes together with the angular periodicity expected from a rotating anisotropic element, indicating continuous electrical modulation of the effective retardance. While as shown in Fig.~\ref{fig:conoscopy_554}, the diattenuation- and polarizance-related elements become appreciable and orientation dependent at \SI{554}{nm}. The altered angular patterns indicate a coupled diattenuating--retarding response, consistent with increased azo-dye absorption at the shorter wavelength.

% \subsubsection{DDLC cells}

% Given the wavelength-dependent polarization response of the DDLC samples, the results measured at 630~nm and 554~nm are analyzed separately. Figure~\ref{fig:conoscopy} presents the experimentally measured Mueller 
% matrix elements of the DDLC cell at \SI{630}{nm} and \SI{554}{nm}, 
% rendered in a conoscopy-style\cite{hazewinkel2011colonoscopy} representation in which the polar angle 
% encodes sample orientation and the radial coordinate encodes the applied 
% voltage. At \SI{630}{nm} (Fig.~\ref{fig:conoscopy_630}), the 
% diattenuation-sensitive elements ($M_{01}$, $M_{02}$, $M_{03}$, $M_{10}$, 
% $M_{20}$, $M_{30}$) remain close to zero across all orientations and 
% voltages, consistent with the expected non-absorbing, pure-retarder 
% behavior of the cell at this wavelength; the retardance-related block 
% ($M_{11}$--$M_{33}$) instead exhibits pronounced, voltage-dependent 
% radial fringes superimposed on a fourfold angular symmetry, reflecting 
% the continuous tuning of retardance with applied voltage at each fixed 
% orientation. At \SI{554}{nm} (Fig.~\ref{fig:conoscopy_554}), in contrast, 
% the diattenuation-sensitive elements acquire clearly non-zero, 
% orientation-dependent values, and the overall angular symmetry of the 
% matrix is visibly broken, indicating the emergence of a coupled 
% diattenuation--retardance response consistent with the onset of azo-dye 
% absorption at this wavelength.

\paragraph{Data cleaning and Structure Prediction}

% Voltage states exhibiting unstable liquid-crystal reorientation were excluded before classification and inversion. The exclusion criterion and list of omitted voltage states are provided in Section 4. The measured Mueller matrices were otherwise retained without explicit removal of their depolarizing component. Consequently, the fitting residuals reported below contain contributions from measurement uncertainty, depolarization, \textcolor{red}{and mismatch} between the DDLC response and the non-depolarizing deterministic model.
Voltage states exhibiting unstable liquid-crystal reorientation were excluded before classification and inversion. The exclusion criterion and list of omitted voltage states are provided in Section 4 of supplementary material.

Predictions from the retained voltage states were combined by probability-based soft voting. For wavelength $\lambda$, the aggregated score for class $c$ was defined as
\begin{equation}
S_c^{(\lambda)}=
\frac{1}{N_\lambda}
\sum_{i=1}^{N_\lambda}
p\!\left(c\mid\mathbf{x}_{\lambda,i}\right),
\end{equation}
where $\mathbf{x}_{\lambda,i}$ denotes the Fourier-domain representation at the $i$th retained voltage state and $N_\lambda$ is the number of states included at wavelength $\lambda$. The wavelength-level prediction was then
\begin{equation}
\hat{c}_{\lambda}=\arg\max_c S_c^{(\lambda)}.
\end{equation}
The voting window was restricted to the experimentally stable voltage regime to reduce the influence of director instability and enhanced depolarization at the excluded states. The classifier used for this analysis was trained on simulated configurations containing up to five elements and achieved a validation accuracy of 87.6\% on the corresponding simulated dataset. At \SI{630}{nm}, soft voting assigned the largest mean probability to PRRP ($S_{\mathrm{PRRP}}=0.396$), followed by PRPR ($S_{\mathrm{PRPR}}=0.289$). At \SI{554}{nm}, PRP received the largest score ($S_{\mathrm{PRP}}=0.583$), followed by RPR ($S_{\mathrm{RPR}}=0.233$). 
The difference between the structures predicted at the two wavelengths should be attributed primarily to the wavelength dependence of dye diattenuation and its effect on parameter identifiability. At 554 nm, which lies within the principal absorption band of the dye, the comparatively strong diattenuation provides sufficient polarization selectivity to constrain the intermediate retarder, which favor a compact PRP representation. At 630 nm, outside the main absorption band, the DDLC can be better regarded as a predominantly retarding element with weak residual diattenuation. However, the residual weak diattenuation can induce the prediction of P elements, while the weak, angle-dependent dichroism may bias the model toward more complex configurations to fit.

% \paragraph{Physics-constrained parameter inversion.}

\paragraph{Physics-constrained parameter inversion.}

As the number of layers increases and the structural model becomes more complex, the parameter-inversion problem may admit multiple solutions that reproduce the measured response almost equally well. Additional physical constraints are therefore introduced to restrict the solution to a physically interpretable space. For the DDLC cell, this is achieved through physics-constrained regularization, guided by the expected optical response of the device. The DDLC sample was modeled as a central voltage-dependent liquid-crystal retarding region bounded by two effective dye-associated diattenuating regions. The data term $\mathcal{L}_{\mathrm{data}}$ in Eq.~\eqref{eq:physics_regularized_loss} is the mean squared difference between the measured and modeled Fourier coefficients (constant, $2\theta$ and $4\theta$ harmonics) of the normalized Mueller-matrix elements, averaged over all voltages. The following three priors enter as soft penalties $\mathcal{R}_q$ based on physical properties of DDLC:

\emph{(i) Parallel outer axes.} Owing to the nominal symmetry of the cell, the principal axes of the two outer diattenuating components were expected to be approximately parallel:
\begin{equation}
\mathcal{R}_{\parallel}(\mathbf{x})=\sin^{2}\!\big(\theta_{P_2}-\theta_{P_1}\big),
\end{equation}
where $\theta_{P_i}$ is the orientation of the $i$-th diattenuating layer.

\emph{(ii) Comparable diattenuation.} The effective diattenuations of the two outer regions were expected to be comparable, which rules out solutions in which one region vanishes while the other carries the whole response:
\begin{equation}
\mathcal{R}_{D}(\mathbf{x})=\frac{1}{N_V}\sum_{v=1}^{N_V}\big[D_1(V_v)-D_2(V_v)\big]^2 ,
\end{equation}
where $D_i(V_v) = \cos 2\gamma_i(V_v)$ denotes the effective diattenuation of the $i$-th diattenuating layer evaluated at voltage $V_v$. This term was applied to the \SI{554}{nm} data, where dye absorption makes these contributions measurable.

\emph{(iii) Alignment at zero voltage.} At zero voltage, the LC director follows the surface-imposed alignment; the retarding and diattenuating axes were therefore expected to be approximately aligned:
\begin{equation}
\mathcal{R}_{0}(\mathbf{x})=\frac{1}{|\mathcal{S}|}\sum_{(r,p)\in\mathcal{S}}\sin^{2}\!\big(\theta_r(0)-\theta_p\big),
\end{equation}
where $\mathcal{S}$ is the set of retarder--diattenuator pairs. This prior is imposed at $V=0$ only. 

The total data regularization term is defined as a weighted sum of these physical priors:
\begin{equation}
\mathcal{R}_q(\mathbf{x}) = \lambda_{\parallel}\mathcal{R}_{\parallel}(\mathbf{x}) + \lambda_{D}\mathcal{R}_{D}(\mathbf{x}) + \lambda_{0}\mathcal{R}_{0}(\mathbf{x}),
\end{equation}
where the weights were set to $\lambda_{\parallel}=\lambda_{0}=1\times10^{-2}$ and $\lambda_{D}=2\times10^{-2}$, roughly one order of magnitude above the residual data loss, so that the priors select among near-degenerate solutions without overwhelming a clearly better fit.
% \begin{equation}
% \mathcal{R}_q(\mathbf{x}) = \lambda_{\parallel}\sin^{2}(\theta_{P_2}-\theta_{P_1}) + \frac{\lambda_{D}}{N_V}\sum_{v=1}^{N_V}\left[D_1(V_v)-D_2(V_v)\right]^{2} + \frac{\lambda_{0}}{|\mathcal{S}|}\sum_{(r,p)\in\mathcal{S}}\sin^{2}(\theta_{r}(0)-\theta_{p})
% \end{equation}

% The weights were set to $\lambda_{\parallel}=\lambda_{0}=1\times10^{-2}$ and $\lambda_{D}=2\times10^{-2}$, roughly one order of magnitude above the residual data loss, so that the priors select among near-degenerate solutions without overwhelming a clearly better fit 

An applied field changes the LC retardance and may also change the projected in-plane orientation of its effective retarding axis. These degrees of freedom are therefore left free: the retardance and diattenuation are assigned an independent value at each voltage, and the orientation of each retarder is allowed to deviate by an offset $\epsilon(V)$ relative to its zero-voltage value. Nothing that the zero-voltage orientations and the relative angles between layers are shared across all voltages. Each effective structure inversion was fitted from multiple random initializations (120 per structure) limited-memory BFGS algorithm with box constraints (L-BFGS-B)\cite{byrd1995limited}, first with $\epsilon$ fixed at zero and then with $\epsilon$ released, followed by a voltage-wise refinement; the converged solution with the lowest total objective was retained as the final estimate. The retrieved parameters are summarized in Table~\ref{tab:inv630}, with the 630 nm results shown on the left and the 554 nm results on the right.

\begin{table*}[t]
    \centering
    \small
    \renewcommand{\arraystretch}{1.2}
    \setlength{\tabcolsep}{3.5pt}
    \begin{threeparttable}
        \caption{Voltage-dependent parameters retrieved from the effective models at \SI{630}{nm} (PRRP) and \SI{554}{nm} (PRP).}
        \label{tab:inv630}\label{tab:inv554}
        \begin{tabular*}{\textwidth}{@{\extracolsep{\fill}}
            S[table-format=1.1]
            @{\hspace{14pt}}
            S[table-format=3.2] S[table-format=1.2] S[table-format=-1.2] S[table-format=1.2] S[table-format=1.2] S[table-format=1.2]
            @{\hspace{18pt}}
            S[table-format=3.2] S[table-format=-1.2] S[table-format=1.2] S[table-format=1.2] S[table-format=1.2]@{}}
            \toprule
            {} & \multicolumn{6}{c}{\textbf{630\,nm\quad(PRRP)}} & \multicolumn{5}{c}{\textbf{554\,nm\quad(PRP)}} \\
            \cmidrule(lr){2-7} \cmidrule(l){8-12}
            \colhead{$V$}{(\si{\volt})} &
            \colhead{$\delta_{\mathrm{LC}}$}{(\si{\degree})} & \colhead{$\Delta\alpha_{\mathrm{LC}}$}{(\si{\degree})} &
            \colhead{$\Delta\alpha_{R}$}{(\si{\degree})} & \colhead{$D_{P1}$}{} & \colhead{$D_{P2}$}{} & \colhead{$\mathcal{L}$}{($10^{-3}$)} &
            \colhead{$\delta_{\mathrm{LC}}$}{(\si{\degree})} & \colhead{$\Delta\alpha_{\mathrm{LC}}$}{(\si{\degree})} &
            \colhead{$D_{P1}$}{} & \colhead{$D_{P2}$}{} & \colhead{$\mathcal{L}$}{($10^{-3}$)} \\
            \midrule
            0.0 & 197.68 & {\refval} & {\refval} & 0.00 & 0.01 & 2.28 & 241.29 & {\refval} & 0.17 & 0.17 & 3.36 \\
            0.5 & 198.31 &    0.02 &   -1.32 & 0.00 & 0.01 & 2.22 & 241.04 &   -0.07 & 0.17 & 0.17 & 3.37 \\
            2.0 & 344.61 &    0.28 &   -4.50 & 0.00 & 0.01 & 1.69 & 273.76 &   -0.47 & 0.05 & 0.05 & 3.55 \\
            \addlinespace[2pt]
            \cmidrule[\lightrulewidth]{1-12}
            \addlinespace[2pt]
            3.0 & 170.84 &    0.13 &   -0.81 & 0.00 & 0.00 & 1.35 & 114.25 &    0.24 & 0.02 & 0.02 & 3.50 \\
            3.5 & 205.37 &    0.21 &   -2.67 & 0.00 & 0.00 & 1.26 & 158.12 &    0.22 & 0.02 & 0.02 & 2.58 \\
            4.0 & 229.76 &    0.32 &   -4.27 & 0.00 & 0.00 & 1.21 & 187.34 &    0.23 & 0.02 & 0.02 & 1.98 \\
            4.5 & 248.23 &    0.47 &   -5.76 & 0.00 & 0.00 & 1.18 & 209.05 &    0.22 & 0.02 & 0.02 & 1.69 \\
            5.0 & 262.92 &    0.69 &   -7.03 & 0.00 & 0.00 & 1.18 & 225.82 &    0.23 & 0.01 & 0.01 & 1.40 \\
            \bottomrule
        \end{tabular*}
        \begin{tablenotes}[flushleft]
            \footnotesize
            \vspace{3pt}
            \item[] \emph{Notes:}
            $\delta_{\mathrm{LC}}$, LC retardance (modulo \SI{360}{\degree});
            $\Delta\alpha$, orientation offset relative to \SI{0}{\volt} (dashes: zero by construction);
            $D_{P1}, D_{P2}$, diattenuations of the two outer layers (at \SI{554}{nm};
            $\mathcal{L}$, residual fitting loss.
            The rule after \SI{2.0}{\volt} separates the low-field region from the stable LC-response regime (\SIrange{3.0}{5.0}{\volt}).
        \end{tablenotes}
    \end{threeparttable}
\end{table*}

\paragraph{Response at \SI{630}{nm}.}

The retrieved PRRP solution confirms that the DDLC response at \SI{630}{nm} is predominantly retarding. One effective $P$ component converged to $D_{P1}=0$ at every retained voltage, while the second reached a maximum of only $D_{P2}=0.008$ and approached zero at high voltage. The data therefore provide little evidence for a resolvable diattenuating contribution at this wavelength.

The fitted model comprises the voltage-dependent LC retarder cascaded with an additional retarder of $348.85^\circ$ (equivalent to a weak residual retardance of $-11.15^\circ$) whose Mueller matrix closely approximates the identity matrix. A serial combination of linear retarders is generally equivalent to an elliptical retarder; when their axes coincide, however, it reduces exactly to a single linear retarder whose retardance is the algebraic sum of the component retardances~\cite{miller2022generalized}. At zero voltage, the fitted retarder axes were coincident, making the two-retarder representation indistinguishable from a single effective linear retarder. Across the stable high-voltage states from 3 to \SI{5}{V}, their relative orientation increased only from approximately $0.94^\circ$ to $7.72^\circ$. Because the additional retarder was close to a full-wave element, the departure from a single predominantly linear-retarding response remained weak.

The mean voltage-resolved loss at \SI{630}{nm} was $\mathcal{L}_{630}=1.55\times10^{-3}$. Exchanging the assignments of the LC and additional retarder produced the same loss within the reported precision. Together with the near-zero fitted diattenuations, this degeneracy indicates that PRRP is an overparameterized but numerically admissible description of an effectively retarder-dominated response.

\paragraph{Response at \SI{554}{nm}.}

At \SI{554}{nm}, the constrained PRP model yielded a mean loss of $\mathcal{L}_{554}=2.68\times10^{-3}$. At zero voltage, the fitted orientations were $\alpha_{P1}=89.99^\circ$, $\alpha_{\mathrm{LC}}=90.04^\circ$, and $\alpha_{P2}=90.09^\circ$. Thus, the two effective diattenuation axes were mutually aligned to within $0.10^\circ$, and the LC axis differed from their common direction by no more than $0.05^\circ$.

Within this constrained representation, the two individual diattenuations decreased from approximately 0.17 at zero voltage to 0.01 at \SI{5}{V}; their combined effective value decreased from 0.33 to 0.02. This trend is consistent with field-induced reorientation of the LC director and coupled dye molecules. As the director tilts toward the applied field, the in-plane projection of the dye transition dipoles is reduced, decreasing the polarization-dependent absorption observed at normal incidence. The retrieved reduction in diattenuation should therefore be interpreted as a change in the projected absorption anisotropy, rather than necessarily as a reduction in local molecular order.

The projected LC-axis orientation varied by less than $0.5^\circ$ over the retained voltage range. The dominant voltage-dependent quantities at \SI{554}{nm} were therefore the LC retardance and the common diattenuation strength. Regularizing the two outer components toward a symmetric response increased the loss by approximately 7.8\% relative to unconstrained independent diattenuations, but produced a more identifiable parameterization consistent with the nominal cell symmetry.

Overall, the two experimental sample groups provide complementary validation of the proposed framework. The commercial-element assemblies demonstrate quantitative configuration classification and layer-resolved parameter recovery under controlled conditions with known ground truth. The DDLC measurements further show that the framework can identify wavelength-dependent effective structures and decouple their voltage-dependent retardance and diattenuation contributions in a more complex optical system. Despite some ambiguities in the recovery of weakly identifiable cascaded transformations, the physically consistent voltage-dependent trends and low residual losses support the framework's ability to capture the main polarization mechanisms of the DDLC cell. Taken together, these results demonstrate that the Fourier-domain representation can bridge simulated training and experimental measurements while retaining physically interpretable information.

\section{Conclusion}

The present study advances the application of deep learning in polarimetry from hierarchical structure prediction toward layer-wise optical parameter inversion. To the best of our knowledge, it establishes the first Mueller-matrix structure-adaptive  framework that integrates deep-learning with optimiztion-based parameter estimation for multilayer polarization cascades. By representing the angle-dependent Mueller matrix elements through Fourier-series coefficients, the framework connects discriminative representation learning with the Stokes--Mueller formalism: deep learning selects the most plausible cascade model, and Fourier-domain data consistency subsequently determines its physical parameters. Experimental measurements further demonstrate that representations learned from simulated cascaded systems remain informative under realistic polarimetric measurement conditions.

The two experimental sample groups provide complementary evidence for the effectiveness and versatility of the proposed approach. For the commercial-element assemblies, the model transferred from simulated training data to measured Mueller matrices and achieved an overall configuration-classification accuracy of 86.15\%. The recovered layer-wise parameters also showed good agreement with the reference values, with most absolute deviations below $3^\circ$ and all but two below $5^\circ$. The experiments of DDLC samples demonstrated framework's ability to characterize more complex and dispersive optical system. The retrieved effective models reproduced the principal wavelength- and voltage-dependent characteristics of the cell: a predominantly retarding response with negligible diattenuation at \SI{630}{nm}, and a coupled diattenuating--retarding response at \SI{554}{nm}, for which the recovered diattenuation decreased systematically with increasing voltage. Incorporating partial physical priors into parameter inversion is a promising direction for yielding more realistic solutions. These trends are consistent with the expected field-induced reorientation of the liquid-crystal director and dye molecules, supporting the physical interpretability of the inferred effective models.

Overall, the proposed framework establishes a structure-adaptive route from angle-resolved Mueller-matrix measurements to layer-resolved physical interpretation. By combining deep-learning-based structure selection with Fourier-domain parameter inversion, it enables systems with different layer numbers and element sequences to be analyzed in a customized manner. The demonstrated framework also provides a foundation for incorporating depolarization effect and off-center rotational geometries. Extending these capabilities to spatially resolved measurements could enable structure-adaptive polarimetric analysis as a powerful tool for characterizing advanced multilayer optical materials and anisotropic material systems.

\begin{backmatter}
\bmsection{Funding}
Financial support from the China Scholarship Council (202306030070), Ministerio de Ciencia e Innovaci\'{o}n,  Fondos FEDER (PID2024-156240OB-C22, PDC2022-133332-C21), Generalitat de Catalunya (2021SGR00138) and CIPROM/2024/90 funded by Generalitat Valenciana (spain).
% Content in the funding section will be generated entirely from details submitted to Prism. Authors may add placeholder text in this section to assess length, but any text added to this section will be replaced during production and will display official funder names along with any grant numbers provided. If additional details about a funder are required, they may be added to the Acknowledgment, even if this duplicates some information in the funding section. For preprint submissions, please include funder names and grant numbers in the manuscript.

% AI tools, such as Claude, were utilized solely for language and grammar editing during the preparation of this manuscript.

% \bmsection{Acknowledgment}

% Additional information crediting individuals who contributed to the work being reported, clarifying who received funding from a particular source, or other information that does not fit the criteria for the funding block may also be included; for example, ``K. Flockhart thanks the National Science Foundation for help identifying collaborators for this work.'' 

\bmsection{Disclosures}
The authors declare no conflicts of interest.

\bmsection{Data availability} Data underlying the results presented in this paper are not publicly available at this time but may be obtained from the authors upon reasonable request.

% \bigskip

% \item If no data were generated or analyzed in the presented research, that should be stated.

% \bmsection{Data availability} No data were generated or analyzed in the presented research.
% \end{enumerate}

% \bigskip

% \noindent Data availability statements are not required for preprint submissions.

% \bmsection{Supplemental document}
% A supplemental document must be called out in the back matter so that a link can be included. For example, “See Supplement 1 for supporting content.” Note that the Supplemental Document must also have a callout in the body of the paper.

\bmsection{Supplemental document}
See Supplement 1 for supporting content.

\end{backmatter}

\bibliography{ref}

%%%%%%%%%% If preparing manually:
% \begin{thebibliography}{1}
% \newcommand{\enquote}[1]{``#1''}

% \bibitem{Zhang:14}
% Y.~Zhang, S.~Qiao, L.~Sun, Q.~W. Shi, W.~Huang, L.~Li, and Z.~Yang,
%   \enquote{Photoinduced active terahertz metamaterials with nanostructured
%   vanadium dioxide film deposited by sol-gel method,}
%   {\protect\JournalTitle{Optics Express}} \textbf{22}, 11070--11078 (2014).

% \bibitem{Optica}
% {Optica}, \enquote{{Optica Publishing Group},}
%   \url{http://www.opg.optica.org}.

% \bibitem{FORSTER2007}
% P.~Forster, V.~Ramaswamy, P.~Artaxo, T.~Bernsten, R.~Betts, D.~Fahey,
%   J.~Haywood, J.~Lean, D.~Lowe, G.~Myhre, J.~Nganga, R.~Prinn, G.~Raga,
%   M.~Schulz, and R.~V. Dorland, \enquote{Changes in atmospheric consituents and
%   in radiative forcing,} in \enquote{Climate Change 2007: The Physical Science
%   Basis. Contribution of Working Group 1 to the Fourth Assesment Report of
%   Intergovernmental Panel on Climate Change,}  S.~Solomon, D.~Qin, M.~Manning,
%   Z.~Chen, M.~Marquis, K.~B. Averyt, M.~Tignor, and H.~L. Miler, eds.
%   (Cambridge University Press, 2007).

% \end{thebibliography}

\end{document}